\documentclass[11pt,a4paper]{article}
\usepackage{iftex}
\ifPDFTeX
  \usepackage[T1]{fontenc}
  \usepackage{tgtermes,tgheros}
\else
  \usepackage{fontspec}
  \defaultfontfeatures{Ligatures=TeX,Extension=.otf,UprightFont=*-regular,BoldFont=*-bold,ItalicFont=*-italic,BoldItalicFont=*-bolditalic}
\fi
\usepackage[left=25mm,right=25mm,top=22mm,bottom=22mm,headheight=14pt,headsep=11pt,footskip=10mm]{geometry}
\usepackage{amsmath,amssymb,array,booktabs,graphicx,xcolor,fix-cm}
\usepackage[unicode,hidelinks,bookmarksnumbered=true,bookmarksopen=false]{hyperref}
\hypersetup{pdftitle={RH-H3 Infinite: Real-Time and Long-Horizon Audiovisual Generation with a 33B Diffusion Transformer},pdfauthor={Haonan Li, Linxin Guo, Hongyuan Liang, Haojie Ren, Yu Tang, Simeng Tao, Jian Wen, Hao Yang, Xiaoya Yang, Dehai Yu, Huajian Yu, Yihan Zhang, Zhu Zhang, Liangjie Zhou},pdflang={en-US},pdfsubject={Ten minutes of end-to-end 1:1 audiovisual generation on eight RTX 5090 GPUs across two PCIe switches without NVLink}}
\definecolor{slate}{HTML}{324C66}
\definecolor{rulegrey}{HTML}{B0BECC}
\definecolor{textink}{HTML}{101820}
\makeatletter
\def\ps@paper{%
 \def\@oddhead{\vbox{\hbox to\textwidth{\sffamily\fontsize{9}{11}\selectfont\color{slate}RH-H3 Infinite\hfil Audiovisual Generation on Consumer PCIe GPUs}\vskip4pt{\color{rulegrey}\hrule height .4pt}}}%
 \let\@evenhead\@oddhead
 \def\@oddfoot{\hfil{\fontsize{10}{12}\selectfont\thepage}\hfil}\let\@evenfoot\@oddfoot}
\makeatother
\makeatletter
\renewcommand{\section}{\@startsection{section}{1}{0pt}{-11pt}{4.6pt}{\raggedright\sffamily\bfseries\fontsize{14.8}{17.7}\selectfont}}
\renewcommand{\subsection}{\@startsection{subsection}{2}{0pt}{-9pt}{3.8pt}{\raggedright\sffamily\bfseries\fontsize{12.0}{14.5}\selectfont}}
\makeatother
\newcommand{\fig}[3]{\par\nobreak
 \vspace{3pt}\refstepcounter{figure}\label{fig:#1}{\noindent\fontsize{9.65}{11.6}\selectfont\color{slate}\textsf{\textbf{Figure~\thefigure\quad #2}}\quad #3\par}\vspace{5pt}}
\newcommand{\tabtitle}[2]{\par\vspace{8pt}\refstepcounter{table}{\noindent\fontsize{9.8}{12}\selectfont\textsf{\textbf{Table~\thetable\quad #1}}\quad #2\par}\nobreak\vspace{3.5pt}}
\newcommand{\tableleading}{13.5}
\newcommand{\tightdata}{\renewcommand{\tableleading}{11.8}}
\newenvironment{matrixdata}[1]{\begingroup\fontsize{10.1}{\tableleading}\selectfont\setlength{\tabcolsep}{4pt}\noindent\begin{tabular*}{\linewidth}{@{\extracolsep{\fill}}#1@{}}}{\end{tabular*}\par\endgroup\vspace{5pt}}
\newcommand{\lead}[1]{{\sffamily\bfseries #1}\quad}
\newcommand{\para}{\fontsize{10.7}{13.2}\selectfont\setlength{\abovedisplayskip}{6.0pt}\setlength{\belowdisplayskip}{6.0pt}}
\newcommand{\bodyhead}[1]{\par\vspace{3pt}\noindent\textsf{\fontsize{10.15}{12}\selectfont\bfseries#1}\enspace}
\newcommand{\pagesection}[1]{\newpage\renewcommand{\tableleading}{13.5}\typeout{RHH3: #1 starts on page \thepage}\para}
\begin{document}
\color{textink}\para
\thispagestyle{plain}
\pdfbookmark[0]{RH-H3 Infinite}{front}
\begin{center}
  {\sffamily\bfseries\fontsize{16.35}{19.6}\selectfont
   RH-H3 Infinite: Real-Time and Long-Horizon\\
   Audiovisual Generation with a 33B Diffusion Transformer\par}
  \vspace{4pt}
  {\sffamily\color{slate}\fontsize{11.3}{14.5}\selectfont Ten minutes at $1{:}1$ on eight RTX 5090 GPUs across two PCIe switches without NVLink\par}
  \vspace{6pt}
  {\fontsize{11.2}{14.4}\selectfont
    Haonan Li\textsuperscript{*}\quad Linxin Guo\quad Hongyuan Liang\quad Haojie Ren\quad Yu Tang\quad Simeng Tao\quad Jian Wen\\
    Hao Yang\quad Xiaoya Yang\quad Dehai Yu\quad Huajian Yu\quad Yihan Zhang\quad Zhu Zhang\quad Liangjie Zhou\par}
  \vspace{4pt}
  {\setlength{\parskip}{0pt}
   {\fontsize{10.8}{13}\selectfont RunningHub AI Research Team\par}
   {\sffamily\bfseries\color{black}\fontsize{11.8}{14.8}\selectfont haimacloud\par}
   \vspace{2pt}
   {\sffamily\fontsize{9.15}{11.5}\selectfont\color{slate}\href{https://github.com/RH-RunningHub/RH-H3-Infinite}{Code on GitHub}\enspace\textcolor{rulegrey}{\textbar}\enspace\href{https://huggingface.co/RunningHub-Official/RH-H3-Infinite-Weights}{Weights on Hugging Face}\par}}
  {\color{slate}\fontsize{9.35}{12.4}\selectfont \textsuperscript{*}First and corresponding author. All other authors are listed alphabetically by surname in pinyin.\par}
\end{center}
\vspace{-4pt}
{\fontsize{10.65}{13.0}\selectfont
\noindent\lead{Abstract}RH-H3 Infinite sustains \textbf{end-to-end $1{:}1$ audiovisual generation} with the 33B MiniMax-H3 diffusion transformer on eight RTX 5090 GPUs across two PCIe switches without NVLink. Two runs each produced 600.167~s of stereo audio and $768\times1{,}344$ video at 24 fps. From the first request after warm-up to local publication, they took \textbf{596.061 and 596.697~s} (real-time factors \textbf{0.9932 and 0.9942}).
\par
A fixed window bounds per-step work but repeatedly exposes the model to its own predictions. We use four-step self-forcing distillation (4-NFE) and fuse rotation with NVFP4-RHT16 packing. One sparse mask schedules both PCIe transfers and CUDA kernel refills. Compaction cuts requested bytes by 66.81\% per GPU pair and sparse layer during speech. Mean intervals between decoded windows fall from 4.275 to 4.216~s, below the 4.25~s playback budget. Over ten minutes, correction reduces covariance distance by 16.7\% over new latents but barely changes it over the seven latent frames carried forward. A position-matched reference reduces tail distance in all four short-run pairs.
\par
Y3 delays a second anchor by one step for fixed cameras. On one GPU, Curve-AdaLN reduces modulation storage $335\times$ for two-pass rendering ($2{+}2$ or $3{+}3$ steps). The causal SenseNova-Realita model reaches 25.68 fps including decoding on four GPUs. CinemaDirector and a live agent control cuts and response timing. Adaptive $9{+}3$ image and video budgeting halves denoising time at full load.\par}
\par\vspace{8pt}\noindent\includegraphics[width=\linewidth]{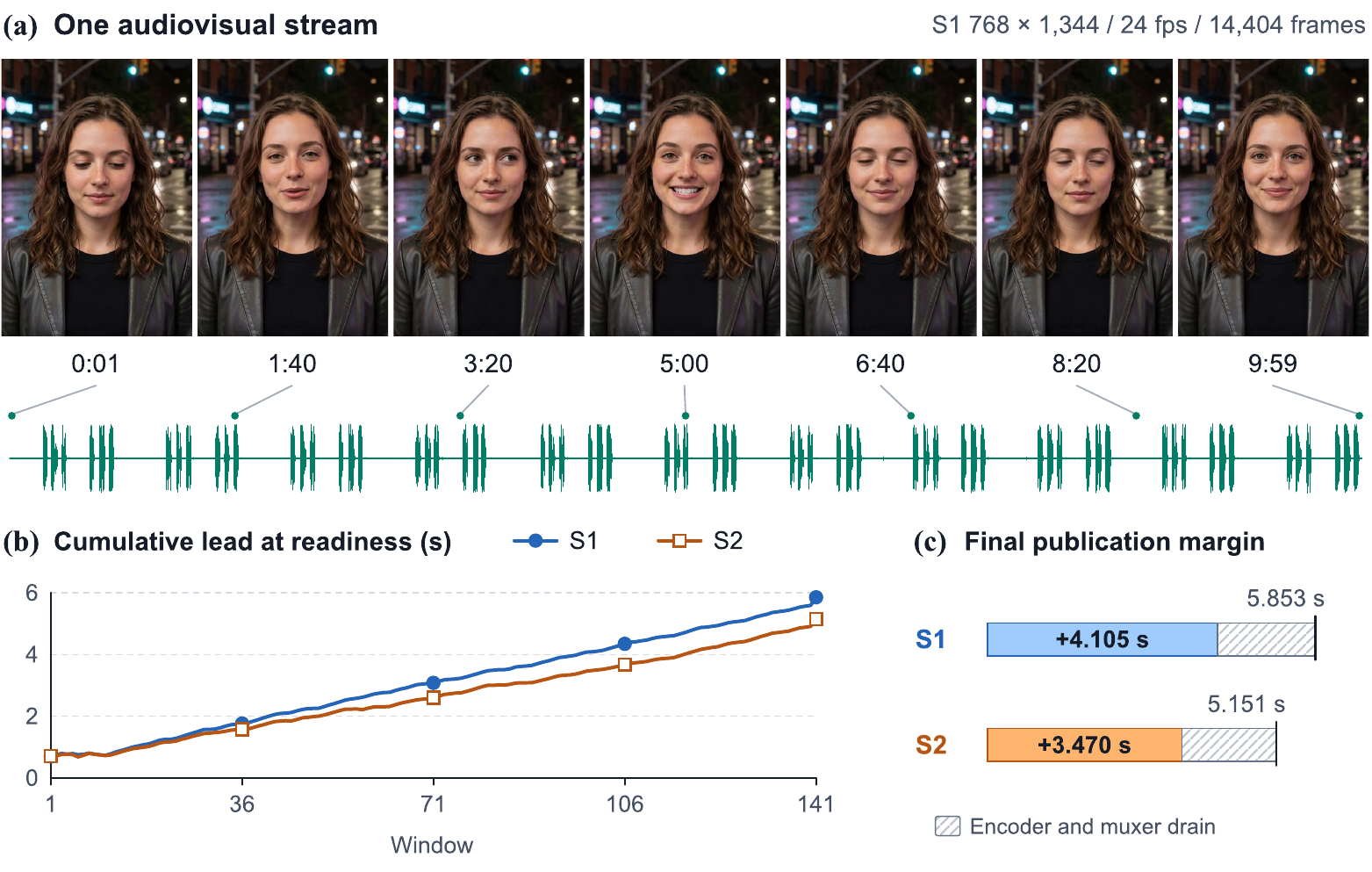}\fig{sample}{Ten minutes on eight RTX 5090 GPUs.}{(a) S1 frames and audio envelope. (b) Ready frames divided by 24 minus elapsed time. (c) Hatching marks finalization and solid bars the margin. Cold start, network delivery and playback are excluded.}
{\fontsize{10.05}{12.5}\selectfont\noindent\lead{Keywords}Audiovisual generation, PCIe, sparse attention, CUDA scheduling, latent continuation\par}
\pagesection{intro}
\section{Introduction}
Can a 33B diffusion transformer sustain real-time audiovisual generation on eight consumer GPUs connected across two PCIe switches without NVLink? MiniMax-H3 was designed for clips of 4 to 15 seconds~\cite{h3}. Extending a shot to ten minutes changes two things at once. The cost of attention can grow with the history, and every error that survives the boundary between clips can influence the next prediction. We study the GPU time per second of finished media and the distribution of the history that conditions each new prediction.

We keep the denoising window fixed. Each ordinary continuation generates 4.25~s of new media and passes only its most recent latent history to the next window. The same layout therefore recurs hundreds of times across layers and denoising steps. This repetition gives us an opportunity to schedule communication in advance. It also identifies exactly which part of the output to inspect for distribution shift.

\bodyhead{Cost per second of published media.}
Building on self-forcing~\cite{self}, we distill a student that conditions on its own continuations. Training and inference share a schedule of four network function evaluations (4-NFE). We prequantize the projections, fuse the activation transform with NVFP4 packing, and split the sequence between two groups of four GPUs (TP4$\times$CP2). The key observation is that many queries request the same remote keys. We compile the union of those requests into PCIe transfers and the individual requests into CUDA tile indices. Over 13 windows, this execution path shortens time to publication by 57.0\% relative to dense PyTorch Flash attention. In two ten-minute streams, each second of finished media costs about \textbf{7.95 GPU-seconds}.

\bodyhead{Distribution shift beyond the native clip length.}
Only seven of the 30 new video latent frames return as history. We separate corrections to the conditioning input from corrections to newly generated latents. Over ten minutes, joint correction reduces covariance distance to the first window across the new region in all ten complete script cycles. Only three cycles show a decrease in the tail. For a fixed camera, Y3 lets the model establish motion before adding a scene anchor at the second evaluation.

\bodyhead{Memory and model architecture.}
On one GPU, the bottleneck shifts to memory capacity. We use Curve-AdaLN~\cite{pruned,wan} to reduce modulation storage by a factor of 335 and split $2{+}2$ or $3{+}3$ evaluations across two resolutions. Peak DiT allocation is 21.60 GiB at the 15, 30 and 60 s checkpoints of a 768p render. We also test which optimizations transfer to SenseNova-Realita~\cite{realita}, a causal model that can cache past keys and values. Four-GPU component estimates span 24.9--26.3 fps at 768p. On eight GPUs they reach 34.95 fps with supplied audio and 32.83 fps with synthesized speech.

\bodyhead{Control over time.}
A continuous shot needs a reliable history. A cut may require a reset, and a live response may require a shorter window. CinemaDirector and the live agent choose when to make those changes. An adaptive budget restricts the number of tokens that up to nine images and three videos add to each window.
\tabtitle{Design choices and their measured effects.}{H3 timing uses one visual reference. Transfer savings are per GPU pair and sparse layer during speech. Y3, single-GPU rendering, Realita and planning are separate experiments.}
\begin{matrixdata}{lllr}
\toprule
Workload & Design choice & Measurement & Sec.\\
\midrule
H3 student & 4-NFE, Exp4c / 080 & SFace 0.7988 at window 12 & \ref{sec:student}\\
H3 projections & NVFP4-RHT16 & $4.69\times$ faster activation path & \ref{sec:rotation}\\
PCIe transfer & Sparse CUDA attention & 66.81\% fewer requested bytes & \ref{sec:bench}\\
H3 publication & 4-NFE, TP4$\times$CP2 & 0.9932 / 0.9942 real-time factor & \ref{sec:results}\\
H3 feedback & Position-matched reference & Lower tail distance in 4/4 pairs & \ref{sec:replay}\\
Fixed camera & Y3, steps 2--4 & 0/11 jumps, corner SSIM 0.968 & \ref{sec:gating}\\
\midrule
One GPU & Curve-AdaLN, $3{+}3$ steps & $1{,}056\times1{,}920$ at 28.44 GiB & \ref{sec:memory}\\
Causal generation & Realita, 4 GPUs & 884 chunks at 25.68 fps & \ref{sec:realita}\\
Planning & $9{+}3$ visual references & DiT time from 79.61 to 38.22 s & \ref{sec:agents}\\
\bottomrule
\end{matrixdata}
\pagesection{overview}
\section{System design for recurrent H3 generation}\label{sec:overview}
MiniMax-H3 jointly denoises audio and video. Its 33B diffusion transformer (DiT) includes about 13B parameters in adaptive layer normalization branches whose modulation outputs can be precomputed. The parameter count excludes the conditioning encoders and codecs~\cite{h3}. We load a prequantized backbone and retain the same joint denoising task at every window.
\par\vspace{8pt}\noindent\includegraphics[width=\linewidth]{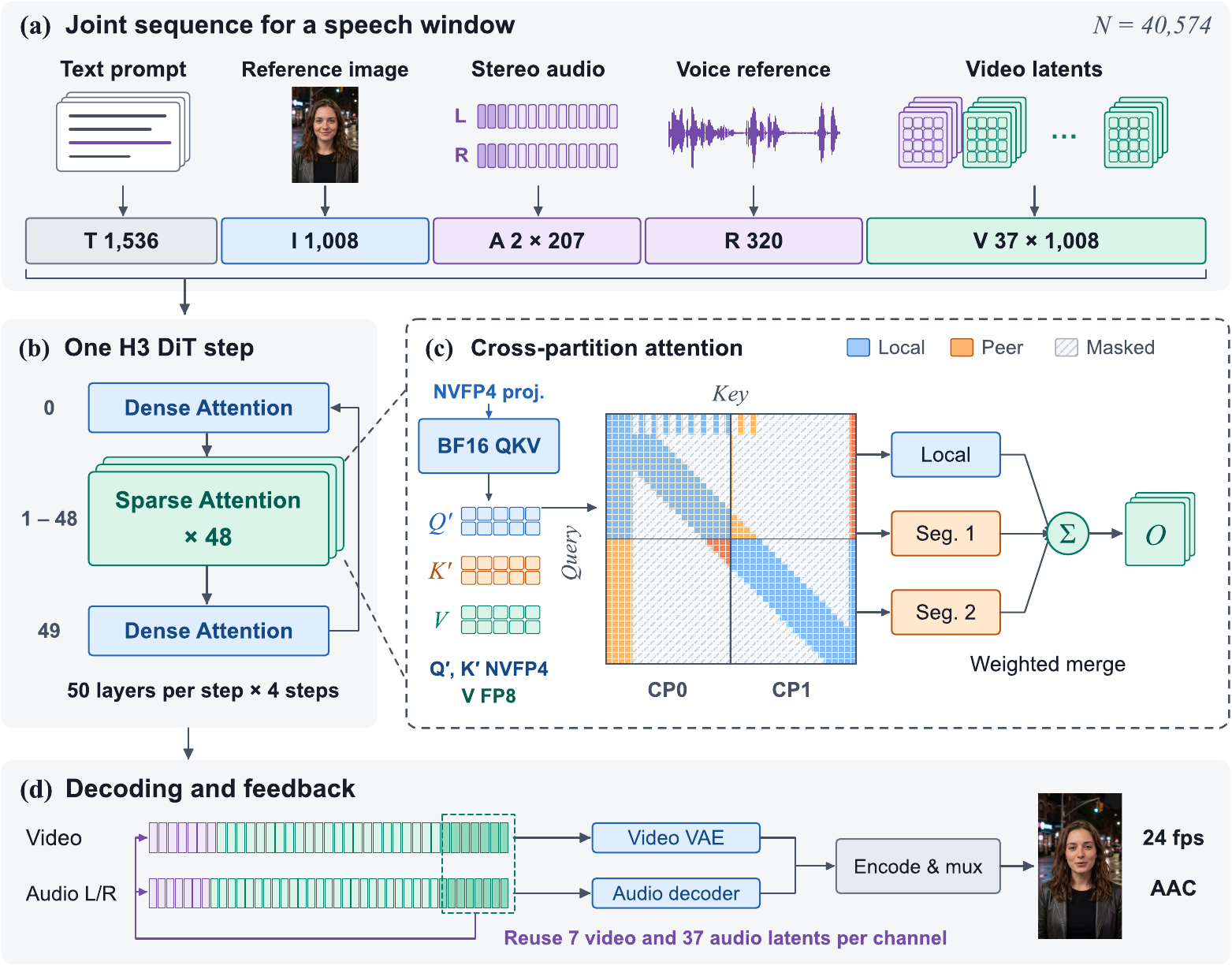}\fig{model}{From multimodal tokens to recurrent generation.}{(a) Token counts are exact. Order and widths are schematic. The image and voice envelope come from the English street scene. (b) The first and last of 50 layers are dense. (c) Each sparse branch normalizes its own output before a weighted merge. (d) Latents feed back before decoding. The frame at right is from S1 at 100 s.}

\bodyhead{One window, two outputs.}
A standard input contains 37 video latent frames, seven inherited and 30 to generate. Each audio channel contributes 37 past and 170 new latents. After overlap handling the window releases $102/24=170/40=4.25$~s of synchronized media. Before decoding, the last seven video latents and the audio tail become the next input. This path carries changes in the denoiser into future windows.

\bodyhead{Two layouts, one execution plan per layout.}
The input contains 40,254 tokens without reference audio and 40,574 with it. Four evaluations of 50 layers visit 192 sparse and eight dense layers per window. In one sparse branch, 159 query tiles per head share 34 remote key tiles. The GPU computes 5,406 tile pairs per head but transfers each remote key tile only once. We preserve this distinction from the attention mask through the CUDA schedule.

\bodyhead{Two tests of the same design.}
The deployed path (D) uses compact transfers and sends the first payload early. We time publication through the last fragment in two separate launches (S1 and S2). We also track the feedback tail across 140 continuations, before frame blending can conceal a change at the seam.
\pagesection{student}
\tightdata
\subsection{Four-step self-forcing distillation}\label{sec:student}
The 50-layer MiniMax-H3 transformer runs four times per window (4-NFE), for 200 layer visits. Drawing on the six-step schedule of Pika H3 Flex~\cite{pika}, we choose four nonuniform noise levels and shift them separately for audio and video. Each evaluation predicts both modalities.
\par\vspace{8pt}\noindent\includegraphics[width=\linewidth]{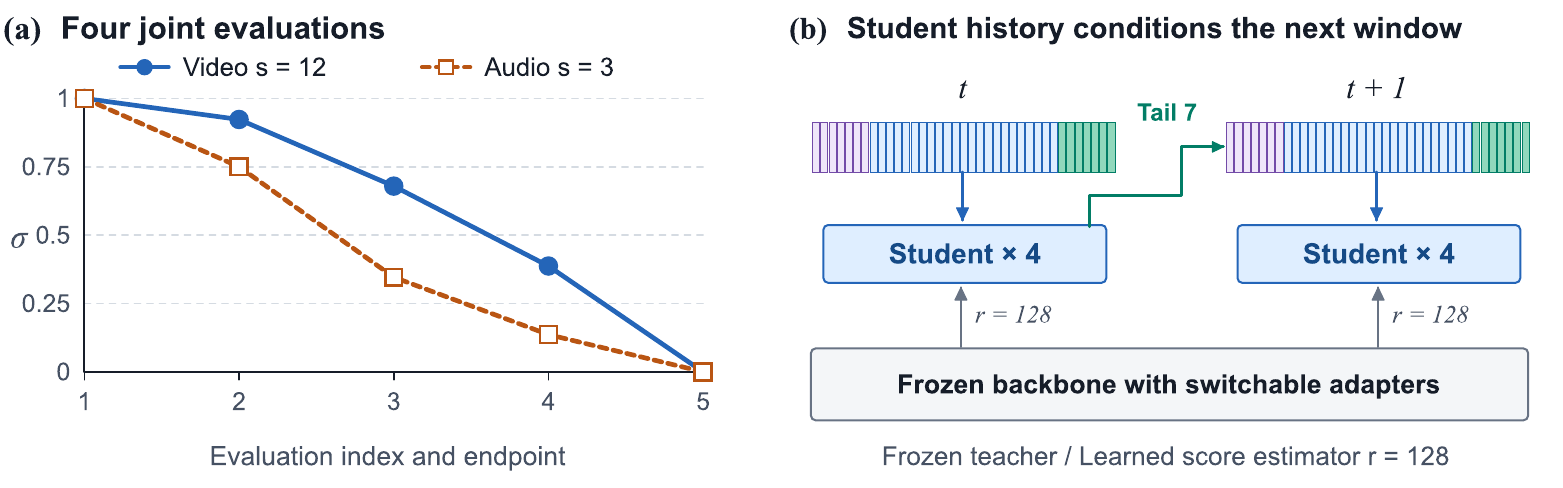}\fig{student}{Four evaluations and a recurrent student.}{(a) Noise level before each evaluation, followed by the clean endpoint. (b) Seven video latents from the student form the next history. Training shares the backbone across three roles.}
\bodyhead{Matching the state seen at inference.}
The frozen MiniMax-H3 backbone~\cite{h3} supplies the teacher prediction with adapters disabled. The student and the learned score estimator each use a separate rank-128 LoRA adapter~\cite{lora}. The default Exp4c recipe initializes both from our Exp2 / 40 checkpoint. We train the student with NVFP4 forward passes and straight-through gradients, then merge its adapter into the inference weights offline.

We use self-forcing~\cite{self} on eligible live-action samples. With probability 0.65, the student conditions on up to three windows it generated. Training and inference share the four steps, history noise and overlap restoration. We combine distribution matching~\cite{dmd} with video and clean-speech regression. Later variants match feature moments at layers 12, 24, 36 and 46, regularize spectral power and channel covariance, and supervise decoded interior and tail crops.
\tabtitle{Internal checkpoints over 12 windows.}{P1 and P2 denote training phases. Seam columns summarize local peaks. DoG is the ratio of difference-of-Gaussians responses in the last and first windows. Portrait is final-window SFace. CER uses the original speech protocol.}
\begin{matrixdata}{lrrrrr}
\toprule
Checkpoint & Mean seam & Max seam & DoG ratio & Portrait & CER\\
\midrule
Exp1 / P1-180 & 5.299 & 13.573 & 0.574 & 0.8003 & 0.0000\\
Exp1 / P2-040 & 5.722 & 15.605 & 1.044 & 0.7741 & 0.0093\\
Exp1 / P2-080 & 6.795 & 8.216 & 3.338 & 0.8235 & 0.0000\\
Exp2 / 40 & 3.751 & 5.896 & 0.870 & 0.8339 & 0.0000\\
Exp2 / 40 EMA & 4.685 & 17.819 & 0.614 & 0.8141 & 0.0093\\
Exp2 / 80 & 5.399 & 6.874 & 2.499 & 0.7785 & 0.0093\\
Exp2 / 80 EMA & 4.282 & 5.497 & 1.138 & 0.7551 & 0.0093\\
\midrule
Exp4 / 080 & 3.404 & 4.556 & 0.999 & 0.8169 & 0.0000\\
Exp4 / 120 & 3.781 & 5.211 & 1.106 & 0.9115 & 0.0000\\
Exp4b / 040 & 5.849 & 9.977 & 1.489 & 0.7972 & 0.0000\\
Exp4b / 080 & 5.075 & 6.358 & 0.847 & 0.8139 & 0.0000\\
Exp4c / 040 & 3.791 & 5.207 & 1.062 & 0.7744 & 0.0000\\
Exp4c / 080 & 4.028 & 8.838 & 1.014 & 0.7988 & 0.0000\\
\bottomrule
\end{matrixdata}
The mean seam score is 6.795 for Exp1 / P2-080 and 3.751 for Exp2 / 40. At step 80 of Exp2, the exponential moving average (EMA) brings the DoG ratio closer to one but lowers portrait similarity. We use Exp4c / 080 for the primary timing runs.
\pagesection{rotation}
\subsection{NVFP4-RHT16 projection on SM120}\label{sec:rotation}
A shared scale couples the 16 numbers in each NVFP4 block. One large activation can therefore coarsen the representation of its neighbors. Following work on orthogonal transforms for low-precision inference~\cite{quip,quarot}, let $D_s$ be a diagonal sign matrix and $H_{16}$ a normalized Hadamard matrix. For an activation block $X_b$ and a weight block $W_b$ along the reduction dimension,

\[
 Q=D_sH_{16},\qquad QQ^\top=I,\qquad
 (X_bQ)(W_bQ)^\top=X_bW_b^\top .
\]

The identity holds before rounding. We store transformed, quantized weights and their scales directly in the checkpoint. Only the activations require a transformation at inference.
\par\vspace{8pt}\noindent\includegraphics[width=\linewidth]{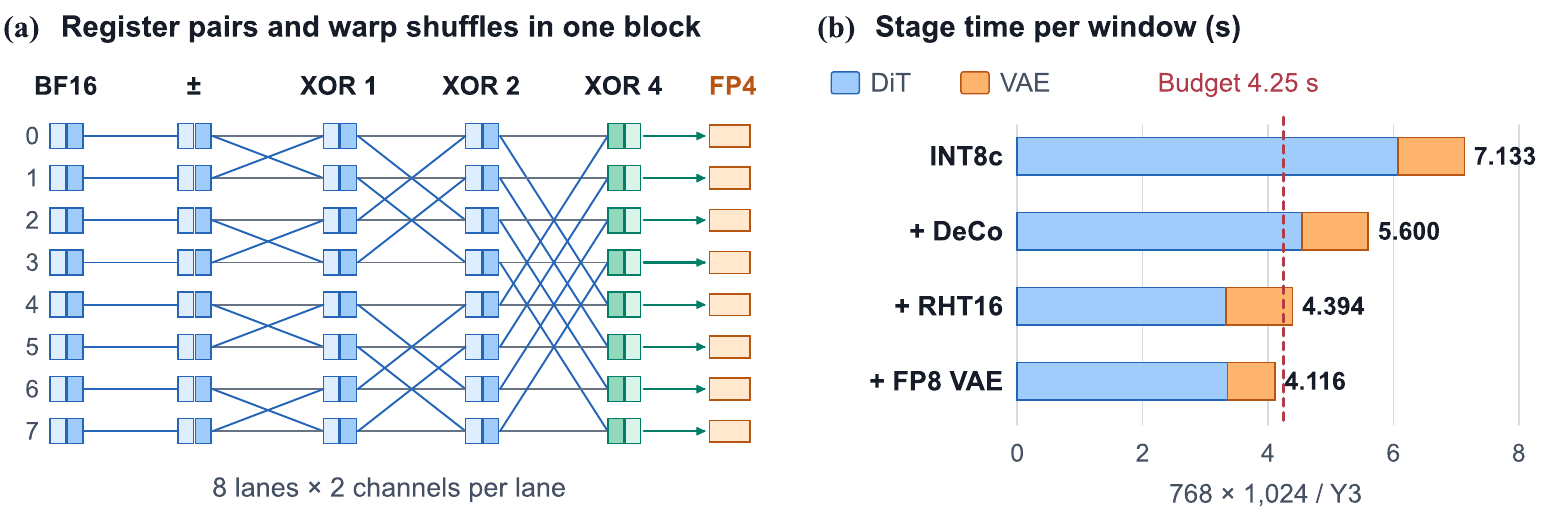}\fig{rotation}{Fusing the activation transform with packing.}{(a) A lane holds two channels. Three XOR exchanges follow a register butterfly. (b) Earlier 12-window, four-step measurements at $768\times1{,}024$. The bars add DiT and decoder time. The last bar also changes the VAE.}

\bodyhead{Warp-level implementation.}
One warp reads 128 bytes of BF16 data. Four groups of eight lanes each transform 16 channels. A register sum and difference precede exchanges at XOR offsets 1, 2 and 4. The kernel packs pairs into E2M1 and writes FP8 scales in the cuBLASLt block layout. We maintain one handle per GPU. The activation path fell from 1.656 to 0.353 ms per layer in the operator benchmark, a $4.69\times$ speedup. Quantization and matrix multiplication together took 3.150 ms per layer.
\tabtitle{First continuation under six numerical paths.}{Errors are relative $\ell_2$ distances to BF16 Flash. PSNR compares decoded video with the same reference. Hybrid denotes a mixed projection policy. Seam is the maximum around the first boundary.}
\begin{matrixdata}{lrrrrr}
\toprule
Linear / attention & Video error & Audio error & PSNR (dB) & Seam & SFace\\
\midrule
BF16 / Flash & 0.0000 & 0.0000 & -- & 4.433 & 0.8271\\
FP4 / Flash & 0.3058 & 0.7808 & 21.94 & 5.428 & 0.8720\\
RHT16 / Flash & 0.2622 & 0.5529 & 25.66 & 6.015 & 0.8664\\
Hybrid / Flash & 0.3201 & 0.6625 & 20.84 & 7.286 & 0.8690\\
FP4 / DeCo & 0.2812 & 0.7340 & 23.14 & 5.798 & 0.8767\\
Hybrid / DeCo & 0.3137 & 0.8157 & 21.48 & 8.173 & 0.8745\\
\bottomrule
\end{matrixdata}

With Flash fixed, RHT16 reduces audio error from 0.7808 to 0.5529 and improves video PSNR by 3.72 dB. The seam score rises slightly. The six paths above test the first continuation. Figure~\ref{fig:rotation}b times RHT16 with DeCo over 12 windows. The 13-window comparison in Section~\ref{sec:speed} holds the prequantized projection fixed.

\bodyhead{What reaches the playback budget?}
In the earlier $768\times1{,}024$ test, replacing the INT8 linear path with NVFP4-RHT16 under DeCo cuts DiT time from 4.540 to 3.334 s. Adding 1.060 s of decoding leaves the window at 4.394 s. Parallel decoding reduces the sum to 4.116 s. This smaller-grid study explains why the full pipeline also needs a parallel decoder.
\pagesection{devices}
\section{Mapping sparse attention to the PCIe topology}\label{sec:devices}
\subsection{Parallelism on a PCIe node without NVLink}
Our node has eight RTX 5090 GPUs with 32\,GiB each. Four GPUs under the same PCIe switch form a tensor-parallel group (TP4, topology label PIX). We split the sequence between two such groups using two-way context parallelism (CP2). Traffic between groups also traverses the host interconnect between NUMA nodes (SYS). Each group shares projection and feed-forward work. Across groups, device $d$ pairs with $d+4$ for $d\in\{0,1,2,3\}$. The peers split the sequence for the same 14 heads.
\par\vspace{8pt}\noindent\includegraphics[width=\linewidth]{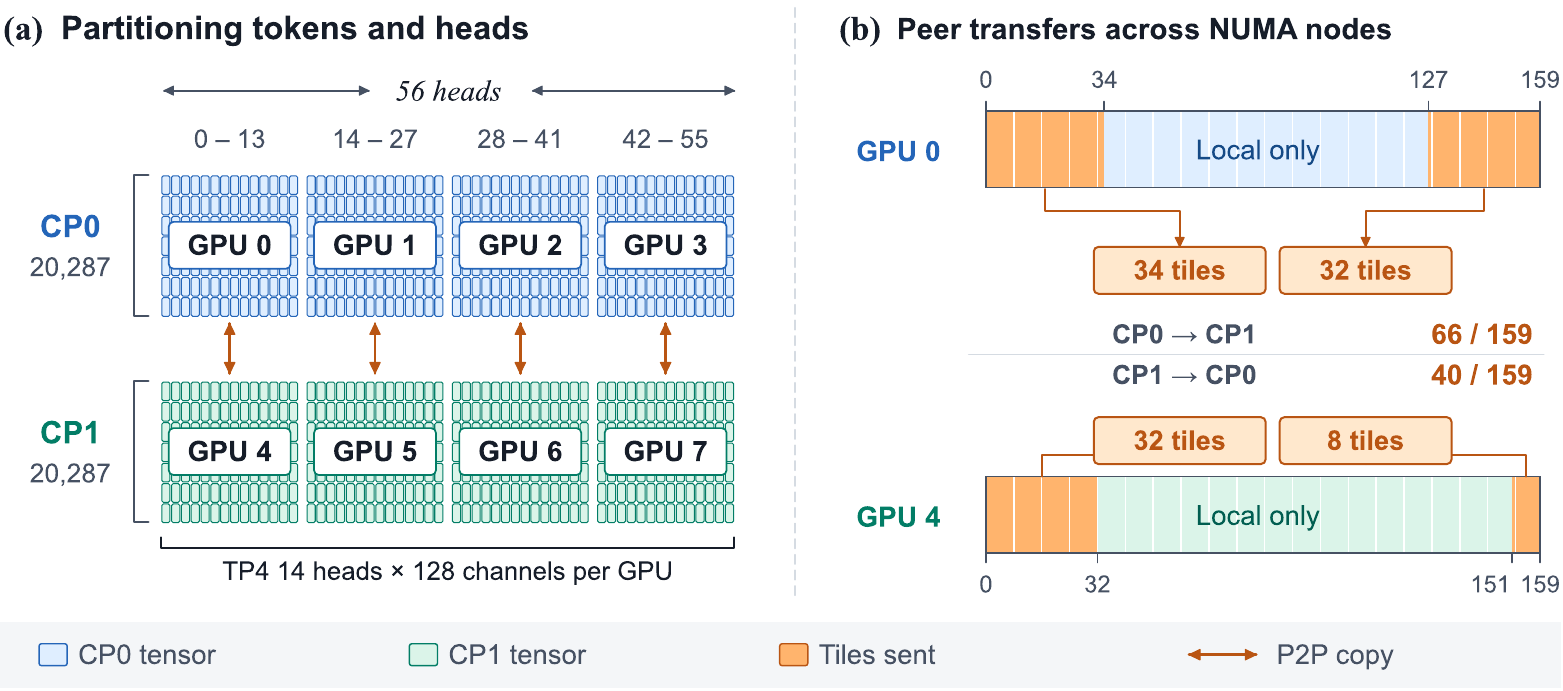}\fig{f3}{Partitioning and peer transfers.}{(a) Rows partition tokens. Columns partition 56 heads. Devices in the same column form a pair. (b) The strips for GPUs 0 and 4 show source tiles in index order. Orange spans cross the boundary. All pairs transfer the same spans for different heads.}

\bodyhead{From token rows to heads.}
Each GPU normalizes and modulates its local rows, then encodes the activations and scales for NVFP4 projection. A copy stream gathers the three other input shards through asynchronous peer-to-peer (P2P) transfers. The compute stream projects local rows first, then processes each incoming shard as its event fires. The query, key, and value projections produce $3\times14\times128=5\,376$ channels per GPU. A CUDA kernel fuses query and key normalization, rotary position encoding on the first 96 dimensions, and the three-way split. A Triton kernel transposes the results to $[B,S_q,14,128]$, where $B$ is the batch size and $S_q$ is the token count in this partition.

\bodyhead{From heads back to token rows.}
After attention, each GPU holds $14\times128$ channels for all rows in the partition. We split the output by destination row. Let $I_d$ denote the rows assigned to device $d$, and let $A_j$ and $W_j$ denote the attention output and projection weights of head shard $j$. The destination computes
\begin{equation}
   Y[I_d]=\sum_{j=0}^{3} A_j[I_d]\,W_j .
\end{equation}
Four cuBLASLt GEMMs use accumulation coefficients of $0,1,1,1$. The local product initializes an FP32 buffer. Each incoming slice contributes another product before the gated residual update. Shard transfers and local accumulation perform the reduction without a separate four-GPU all-reduce. The feed-forward sublayer reuses this schedule.

\subsection{Keeping the encoders and decoders resident}
We load the prequantized checkpoint directly. The TP8 Qwen3-VL encoder reuses the reference prefix and runs bucketed CUDA graphs. After denoising, the FP8 video decoder assigns tile $i$ of temporal group $t$ to GPU $(tN+i)\bmod 8$, where $N$ is the spatial tile count. Audio decoding waits for the same input event on a separate stream. Completion events let the worker assemble synchronized output without serializing the two decoders.
\pagesection{mask}
\subsection{Candidate spans and per-query masks}
For a $768\times1{,}344$ video with 37 latent frames, text, reference image, target audio, and reference audio contribute 1,536, 1,008, 414, and 320 tokens, respectively. The prefix thus contains 3,278 tokens. Each video latent frame contributes 1,008 more, giving $N=3\,278+37\times1\,008=40\,574$. Each partition divides its 20,287 tokens into 159 tiles of up to 128 tokens. Both last tiles contain 63 tokens. The prefix spans the first 26 tiles of CP0. A mixed prefix and video tile counts as a prefix tile.

\par\vspace{8pt}\noindent\includegraphics[width=\linewidth]{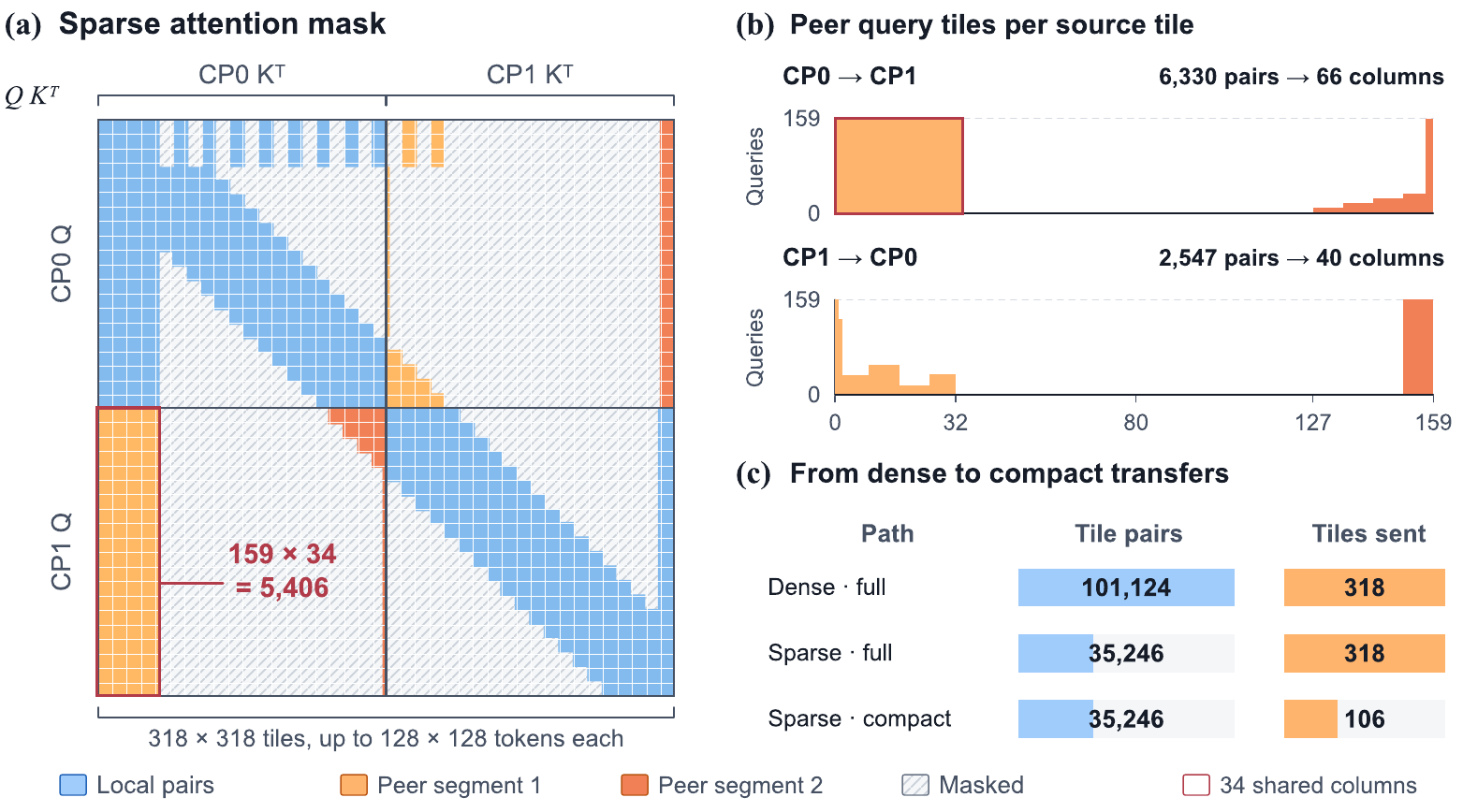}\fig{f4}{Compute and transfer costs under a fixed sparse mask.}{(a) Rows index query tiles and columns index key tiles. All CP1 queries share the first 34 CP0 columns outlined in red. (b) The height at each source tile counts remote query tiles that use it. (c) At a fixed sparse mask, compact transfers reduce the tile count from 318 to 106.}

\bodyhead{Candidate spans.}
We budget $\lceil1\,008/128\rceil=8$ tiles per latent frame. For a boundary width of $h$ frames, each partition retains a band of $8h$ tiles next to the split. CP0 groups the prefix and the next eight anchor tiles into one span. CP1 retains its last eight tiles. All queries see the anchor span in the other partition. These spans align to tile boundaries and may cover partial video frames.

\bodyhead{Query selection.}
Let $[u_q,v_q]$ and $[u_k,v_k]$ be the inclusive ranges of latent frames covered by two video tiles. For local video keys and remote boundary keys, a query selects tiles within a radius of $r$ latent frames using
\begin{equation}
 d(q,k)=\max\{0,u_q-v_k,u_k-v_q\}\le r .
\end{equation}
Video queries in CP0 also read the local prefix and initial frame. Those in CP1 also read the local final frame. Prefix queries retain the full prefix and the eight local tiles nearest the split. They sample local video tiles and remote boundary tiles whose first latent-frame index is even. If a query selects no remote boundary tiles, we include the two closest to the split. Our default is $r=h=4$.

\bodyhead{Truncation at the split.}
The candidate spans restrict access before the radius test. Since 1,008 is not divisible by 128, even at $r=h=4$ the bands omit 7 and 8 cross-partition video tile pairs that satisfy the test in the two directions. Without reference audio, 24 pairs are omitted in total. The fixed-mask comparison therefore tests transfer equivalence within the selected set.

\bodyhead{Source and segment indices.}
In a transmitted span $[a,b)$, source tile $k$ maps to local index $i=k-a$. If the source partition has $m$ tokens, a load addresses $[128(a+i),\min\{128(a+i+1),m\})$. The final span of CP1 starts at tile 151, so index 7 maps to tile 158 with exactly 63 valid keys. We use this mapping to verify both transfer layouts.
\pagesection{encoding}
\section{CUDA kernels and scheduling for sparse attention}\label{sec:encoding}
\subsection{Decoupling the first payload from the key scales}
Key codes precede the scales, which depend on a peer reduction. We split preparation into three CUDA graphs so that the first payload can move before the scales arrive.

\bodyhead{$G_1$ \enspace Values and decomposition basis.}
Both peers transpose Q, K, and V and produce FP8 values, block means, and flags. CP0 samples $\max(\lfloor m/256\rfloor,64)$ of its $m$ rows. The default speech layout selects 40 visual and 39 text or audio rows. CP0 computes a rank-32 basis $U^\top$ for each head and sends $14\times32\times128\times2=114\,688$ bytes of BF16 data to CP1.

\bodyhead{$G_2$ \enspace Encoding and reduction.}
CP1 starts encoding queries and keys when it receives the basis. DeCo-Attention~\cite{deco} augments each 128-dimensional representation with two groups of 32 compensation channels. Each peer reduces six FP32 maxima and sends 24 bytes to its partner. The first segment's key codes, values, and value metadata are now available.

\bodyhead{$G_3$ \enspace Shared scales.}
Both peers use the shared maxima to compute query and key scales and score multipliers. D sends the first payload early, appends its scales and sends the second segment with scales attached. C waits for scales. In our traces local attention hides the first transfer, limiting the benefit of an earlier start (Section~\ref{sec:trace}).
\par\vspace{8pt}\noindent\includegraphics[width=\linewidth]{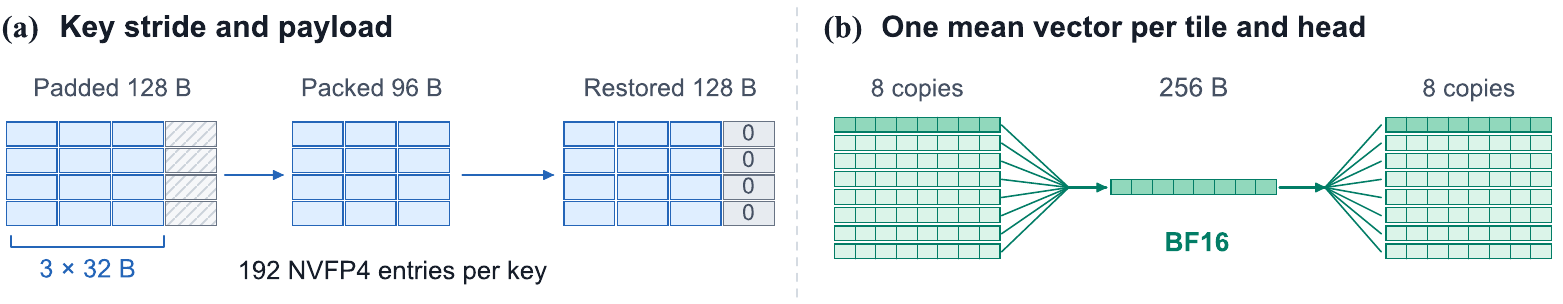}\fig{packing}{Packing and reconstruction.}{(a) Keys use 96 bytes per head. The receiver restores padding. (b) We send one of eight identical mean vectors per head and tile and replicate it on receipt.}
\subsection{Reconstructing the compute layout}
The NVFP4 query--key product accumulates three groups of 64 channels along the reduction dimension. Online softmax encodes unnormalized weights in FP8. The kernel multiplies them by centered FP8 values and restores the mean term with BF16 multiply-accumulates.

For $s$ valid tokens, $t$ tiles, and $H=14$ heads per GPU, let $a(x)=256\lceil x/256\rceil$. Summing values, means, the value scale, flags, keys, and key scales in order gives the requested P2P bytes
\begin{equation}
 \label{eq:pack}L(s,t)=a(128Hs)+a(256Ht)+a(4)+a(4Ht)+a(96Hs)+1\,536Ht .
\end{equation}
Each head and tile uses $3\times512$ aligned bytes of key scales.
\tabtitle{Requests per GPU pair and sparse layer.}{Tile indices start at zero. Spans exclude the upper endpoint. The second payload contains its key scales.}
\begin{matrixdata}{llrrrr}
\toprule
Direction & Source tiles & Tokens & Payload (B) & Scales sent separately (B) & Total (B)\\
\midrule
CP0 $\to$ CP1 & $[0,34)$ & 4\,352 & 13\,772\,032 & 731\,136 & 14\,503\,168\\
            & $[127,159)$ & 4\,031 & 13\,446\,144 & 0 & 13\,446\,144\\
CP1 $\to$ CP0 & $[0,32)$ & 4\,096 & 12\,961\,792 & 688\,128 & 13\,649\,920\\
            & $[151,159)$ & 959 & 3\,208\,960 & 0 & 3\,208\,960\\
\midrule
\multicolumn{5}{l}{Compact, two segments per direction, including basis and maxima} & 44\,922\,928\\
\multicolumn{5}{l}{Full, two segments per direction, same mask, including basis and maxima} & 135\,352\,112\\
\bottomrule
\end{matrixdata}
The basis and maxima add 114,736 bytes to both totals. We exclude intra-group copies and protocol overhead.
\pagesection{kernel}
\subsection{Static indices for branches of unequal length}
We retain DeCo's three-slot pipeline, warp pairing, matrix multiply-accumulate (MMA) operations, and online softmax~\cite{deco}. We add a static index per query tile and indexed refills for unequal query and key/value lengths. Each GPU runs the local branch and then two remote branches. On CP0 all three have 20,287 queries, but the key/value lengths are 20,287, 4,096, and 959. The query count sets the thread-block grid. The key/value count determines addresses and the final tile boundary.

Each branch stores three tables of 32-bit integers. For query tile $q$, \texttt{tile\_cnt} gives the number $n$ of selected tiles, \texttt{tile\_idx} lists the within-segment tile indices $i_0,\ldots,i_{n-1}$, and \texttt{tail\_lim} records the valid length of the last listed tile. We sort and deduplicate the indices. If $n>2$, we leave any partial final tile at the end and rotate the other $m$ indices left by $q\bmod m$. Queries can start at different tiles without changing their access sets.

\par\vspace{8pt}\noindent\includegraphics[width=\linewidth]{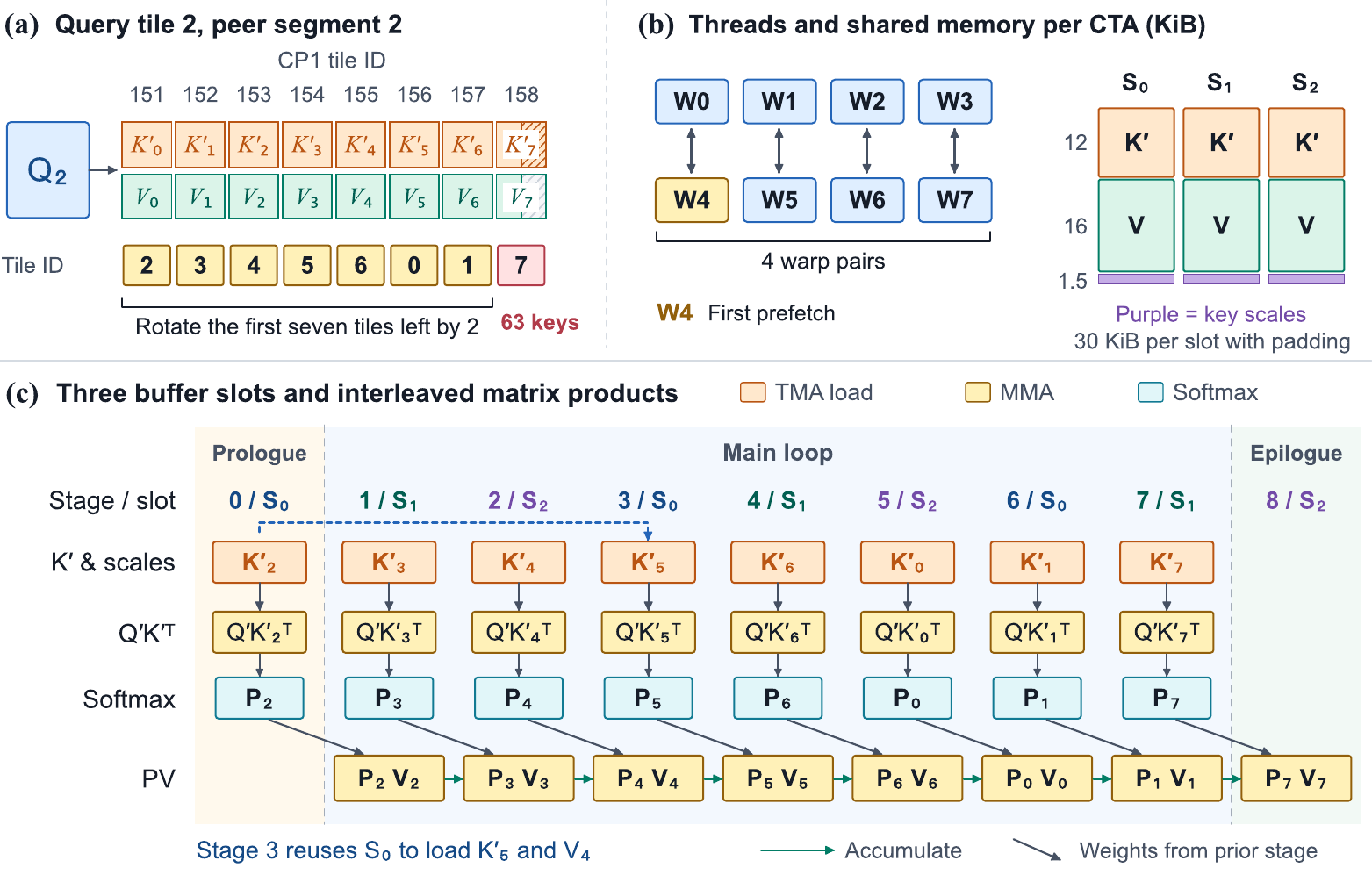}\fig{f5}{A sparse query through the pipeline.}{(a) Query tile 2 on CP0 reads the last segment of CP1. Source tile 158 has 63 valid keys. (b) Eight warps form four pairs and cycle through three slots. (c) Subscripts index tiles within a segment. Diagonal arrows carry the unnormalized weights into the next stage for value accumulation.}
\subsection{Indexed prefetch and refill}
On SM120, each CuTe DSL cooperative thread array (CTA) has 256 threads and handles up to 128 rows of one head. At $B=1$, each branch launches $14\times159=2\,226$ CTAs. Warp 4 initiates the prefetch. At stage $j$, the Tensor Memory Accelerator (TMA) loads $K'_{i_j}$ and its scales into slot $j\bmod3$ together with $V_{i_{j-1}}$ for the preceding weights. The prologue computes scores only. The epilogue completes the value accumulation.

Each warp pair alternates using 64-thread named barriers. While one warp issues MMA instructions for scores or values, its partner can process softmax in registers. Each slot has an arrival barrier and a release counter. The last warp to finish reading a slot triggers the next refill. In Figure~\ref{fig:f5}, stage 3 reuses slot 0 for key tile 5 and value tile 4.

Keys, values, and key scales occupy 12, 16, and 1.5\,KiB per slot, or 30\,KiB with alignment. An 8\,KiB mean buffer and 36 bytes for barriers and counters bring dynamic shared memory to 100,388 bytes per CTA. The 12\,KiB of key codes represent $128\times96$ useful bytes. Adjacent token--head records in global memory are 128 bytes apart, giving a stride of $14\times128=1\,792$ bytes between tokens of a fixed head.
\pagesection{schedule}
\subsection{Event dependencies between compute and copy streams}
For each sparse layout, each GPU captures seven CUDA graphs covering $G_1$ through $G_3$, local attention, two remote branches, and the merge. Copies and event waits connect the graphs. Repeated layouts reuse both graphs and indices. The first and last layers use a dense path with ten graphs and five transfer segments.
\par\vspace{8pt}\noindent\includegraphics[width=\linewidth]{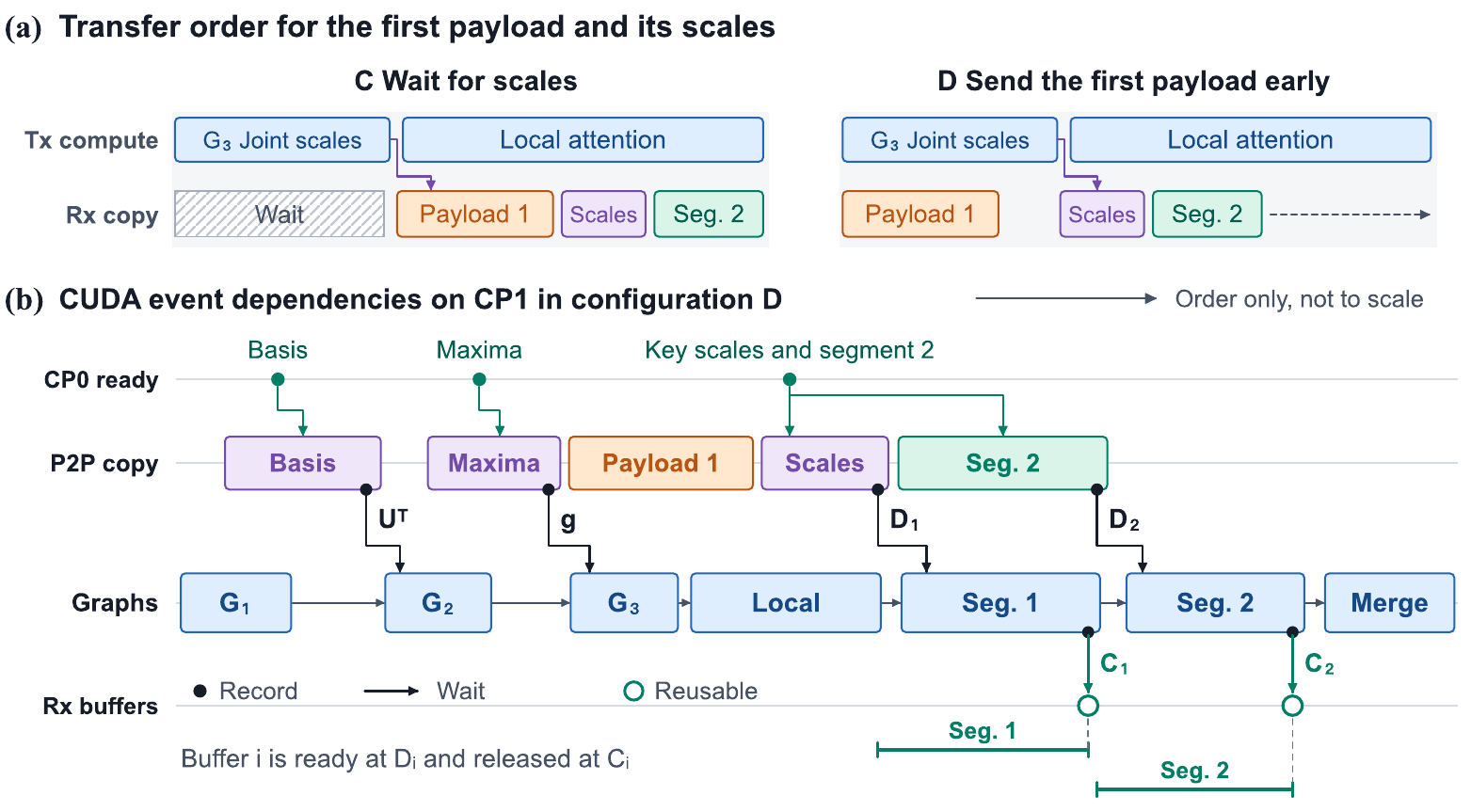}\fig{f6}{From scale dependencies to buffer reuse.}{(a) C and D differ only in when the first payload moves. Both append scales to the second segment. (b) Event $g$ signals arrival of the peer maxima. $D_i$ marks segment $i$ as complete at the receiver. $C_i$ permits the next layer to overwrite it. Horizontal positions encode order only.}

\bodyhead{Within a layer.}
On CP1, $G_2$ waits for the shared basis. The copy stream records $g$ after receiving the peer maxima, then transfers the first payload. The compute stream waits for $g$, runs $G_3$, and starts local attention. On CP0, a separate event after $G_3$ marks both the key scales and the second segment as ready. After both the first payload and its scales arrive, the copy stream records $D_1$ and transfers the second segment. The first remote branch becomes ready at
\begin{equation}
 \label{eq:ready}t_{\rm ready,1}=\max\{t_{\rm local\ end},\,t(D_1)\}.
\end{equation}
The first transfer adds no wait if it finishes before local attention. Given remote branch durations $u_1,u_2$, and ignoring contention and launch overhead, the earliest merge time is $\max\{t_{\rm ready,1}+u_1,t(D_2)\}+u_2$. The second segment can still determine this time even when $D_1$ moves earlier.

\bodyhead{Across layers.}
The compute stream records $C_i$ after consuming segment $i$. The copy stream waits for this event before reusing the corresponding receive buffer. Before reusing a send buffer, the sender waits for the peer to finish reading the previous layer's last segment, number 2 for sparse layers or 5 for dense layers. The shared basis and maxima have separate read-completion events.

\subsection{Merging three branches on a common scale}
Each branch $j\in\{L,1,2\}$ returns a 128-dimensional BF16 row $o_j$, an FP32 base-2 row anchor $m_j$, and the FP32 sum $\ell_j$ of its quantized weights at that scale. Since the branches normalize independently, a simple average loses their relative weights. Setting $m=\max_j m_j$ gives
\begin{equation}
 w_j=\ell_j\,2^{m_j-m},\qquad
 o=\frac{\sum_j w_j\,o_j}{\sum_j w_j+10^{-30}} .
\end{equation}
One Triton launch performs the merge. Each program instance assigns four warps to one row of one head, accumulates in FP32, and stores BF16. The result retains rounding and encoding errors from the individual branches.
\pagesection{feedback}
\section{Latent continuation beyond the native clip duration}\label{sec:feedback}
\subsection{Separating conditioning from history writeback}
The first window generates 37 video latent frames and 207 audio latent frames per channel. Continuation window $t$ inherits the last seven video frames $H_t$ in latent space and the last 37 audio latents per channel. It adds 30 video latent frames and 170 audio latent frames per channel. A single model evaluation updates both modalities jointly. We preserve the original video history for writeback and apply correction $C$ to a separate copy used for conditioning.
\par\vspace{8pt}\noindent\includegraphics[width=\linewidth]{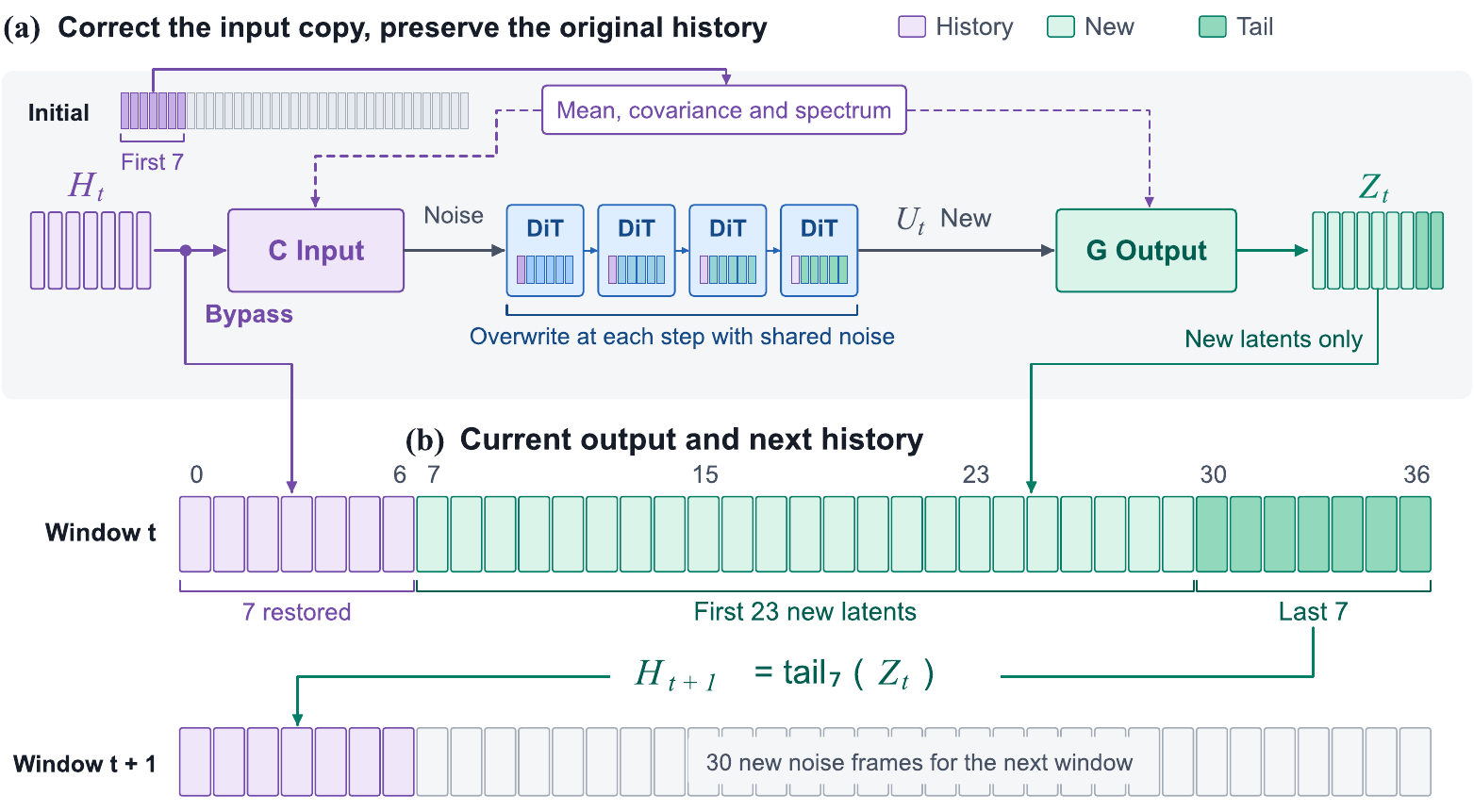}\fig{feedback}{Where the two corrections act.}{(a) The first seven latent frames of the initial window provide the reference. The original history bypasses $C$ at writeback. $G$ acts only on the new region. (b) Indices 30 through 36 supply the next prefix and do not overlap the restored history. Only the video path is shown.}

\bodyhead{Tensor layout.}
The video tensor has shape $[1,24,37,84,48]$ in batch, channel, time, height, and width order. Patches of size $1\times2\times2$ yield $42\times24=1\,008$ rows per frame. The first 7,056 rows hold the history. Each stereo channel has 207 rows of 32 features. The history occupies $[0,37)$ and $[207,244)$. Reference audio occupies a separate conditioning region.

\bodyhead{Injecting history at every step.}
Write $S_s$ for the correction operator at strength $s$. Set $\widetilde H_t=C(H_t)=H_t+\rho\odot[S_1(H_t)-H_t]$, where $\rho=(1,1,0.88,0.72,0.55,0.35,0.20)$ from oldest to newest. At each evaluation $k\in\{1,2,3,4\}$ we overwrite the history with
\begin{equation}\label{eq:noise}
 X^{\rm hist}_{t,k}=(1-\alpha_k)\odot\widetilde H_t+\alpha_k\odot\varepsilon_t,\quad
 \tau^{\rm hist}_{k}=1-\beta_k .
\end{equation}
All four steps reuse the same history noise. For video, we standardize it spatially for each channel and latent frame. The mixing coefficient $\alpha$ and the time label $1-\beta$ can differ. For the newest video frame at step two, they are 0.09 and 0.89. For audio, $\alpha=\beta=0.15$. The full schedule appears on page~\pageref{sec:repro}.

\bodyhead{Updating the new region.}
For either modality, let $x_k$ be the input, $v_k$ the prediction, and $\sigma_k$ the noise coefficient. Under the flow convention~\cite{flow}, we compute a clean estimate $\hat z_k=x_k+\sigma_k v_k$ and update $x_{k+1}=(1-\sigma_{k+1})\hat z_k+\sigma_{k+1}\xi_k$. We resample noise for the first three transitions and set $\sigma_5=0$. For the new portion $U_t$ of the final video estimate, we obtain
\begin{equation}\label{eq:recur}
 Z_t=G(U_t)=S_{0.60}(U_t),\qquad Y_t=[H_t,Z_t],\qquad H_{t+1}=\operatorname{tail}_7(Z_t) .
\end{equation}
Disabling $C$ or $G$ replaces it with the identity. The effect of $C$ passes through the denoiser. Correction $G$ changes the decoder input and the next history. A single decoded frame cannot distinguish how the two interventions propagate.
\pagesection{stability}
\subsection{Anchoring channel statistics and spatial spectra to the first window}
The first seven video latent frames of the initial window supply the reference. All operations take place in latent space and require no pixel alignment. Flatten and center each of the 24 channels to obtain $X\in\mathbb R^{24\times M}$, where $M$ counts temporal and spatial positions. Let $\mu_0$, $\sigma_0$, and $(e_j,\lambda_j)$ denote the reference means, standard deviations, and covariance eigenpairs in descending eigenvalue order. We apply $S_s$ for $s>0$ in the following sequence.

\bodyhead{Mean shifts and channel energy.}
Let $d=\mu-\mu_0$ and $s_d=\max(s,0.90)$. From each channel we subtract $0.92s_d\,\mathrm{sign}(d)(|d|-0.002)_+$, leaving small fluctuations unchanged. We preserve the first eight principal components. For the remaining 16 directions we compute
\begin{equation}\label{eq:pc}
 r_j=\frac{\|e_j^\top X\|^2}{M\max(\lambda_j,10^{-9})},\quad
 a_j=\min\{1,\sqrt{1.10/r_j}\},\quad
 g_j=a_j\min\left\{1,\sqrt{\frac{16.3}{\sum_{i=9}^{24}r_i a_i^2}}\right\}.
\end{equation}
We use unit gain when the corresponding energy is zero. We scale each projection by $1-s(1-g_j)$ and reconstruct the tensor. The per-direction threshold suppresses individual outliers. The aggregate threshold limits simultaneous increases across several directions. When $s<1$, interpolation moves the energy toward the target without guaranteeing a hard upper bound.

\bodyhead{Spectrum and contrast.}
For each channel and latent frame we take an orthonormal two-dimensional real FFT. Let $P$ denote power and $B$ its target ceiling. When $P>B$, we multiply the complex coefficients by $1-\eta(1-\sqrt{B/P})$, preserving phase. We apply the updates in table order. After the inverse transform, we pull the ratio of each channel's standard deviation to its reference toward $[0.99,1.02]$, with a maximum amplification of 1.08 and interpolation strength $s_d$.
\tabtitle{Spectral correction.}{Radius is in cycles per latent sample. Sixteen equal annuli partition $[0,0.72)$. Average power over time first. For reference channel $c$, $P^{\rm hi}_{0,c}$ is the high-band mean, $P_{0,c}(\omega)$ the power at bin $\omega$, and $\bar P_{0,c}$ its annular mean.}
\begin{matrixdata}{llll}
\toprule
Statistic & Selection & Power target $B$ & Strength $\eta$\\
\midrule
Pooled annular mean & Lower radius $\ge0.09$ & $1.03P_0$ & $s$\\
High band per channel & Radius $\ge0.25$ & $1.12P^{\rm hi}_{0,c}$ & $s$\\
Per-channel bin & Radius $\ge0.16$ & $3.2\max(P_{0,c}(\omega),2\bar P_{0,c},10^{-6})$ & $\min(1,1.4s)$\\
\bottomrule
\end{matrixdata}
\subsection{Conditioning drift beyond the native clip duration}
Even with fixed windows, recurrent use of generated history can shift the conditioning distribution away from that seen in training. Fix the script and random draws. Let $\Phi_t,\Phi'_t$ update the joint states $h_t,h'_t$ under two policies. Adding and subtracting $\Phi'_t(h_t)$ gives
\begin{equation}\label{eq:prop}
 h'_{t+1}-h_{t+1}
 =\underbrace{\Phi'_t(h'_t)-\Phi'_t(h_t)}_{\text{propagation of prior differences}}
 +\underbrace{\Phi'_t(h_t)-\Phi_t(h_t)}_{\text{intervention at fixed input}} .
\end{equation}
Suppose $\|\Phi'_t(h'_t)-\Phi'_t(h_t)\|\le L_t\|h'_t-h_t\|$ along the two trajectories. Denote the second term by $\delta_t$. Starting from a common initial window, repeated application of the triangle inequality yields
\begin{equation}\label{eq:bound}
 \|h'_{W}-h_{W}\|\le
 \sum_{t=1}^{W-1}\|\delta_t\|\prod_{j=t+1}^{W-1}L_j .
\end{equation}
Even a small intervention in one window can grow over later steps. Constraining video channel energy alone does not imply $L_t<1$ for the joint update, especially when the audio condition changes.

Replaying a fixed latent input isolates the immediate effect of $G$. Feeding its output back also captures propagation. Speech, pose, and camera motion can all change the distance to the first window. Without access to the training history distribution or a contraction bound, these observations quantify relative drift under feedback but cannot identify out-of-distribution (OOD) events directly.
\pagesection{decode}
\subsection{Overlapping decoder inputs and a shared media clock}
The video variational autoencoder (VAE) decodes groups of seven latents with stride five. The previous window already decoded $[0,7)$. Starting at $[5,12)$ reuses just two latents. In this layout $5n+2$ latent frames decode to $17n+5$ video frames~\cite{diff}. The initial 37 latents yield 124 frames. Each continuation decodes 32 latents into 107 frames.
\par\vspace{8pt}\noindent\includegraphics[width=\linewidth]{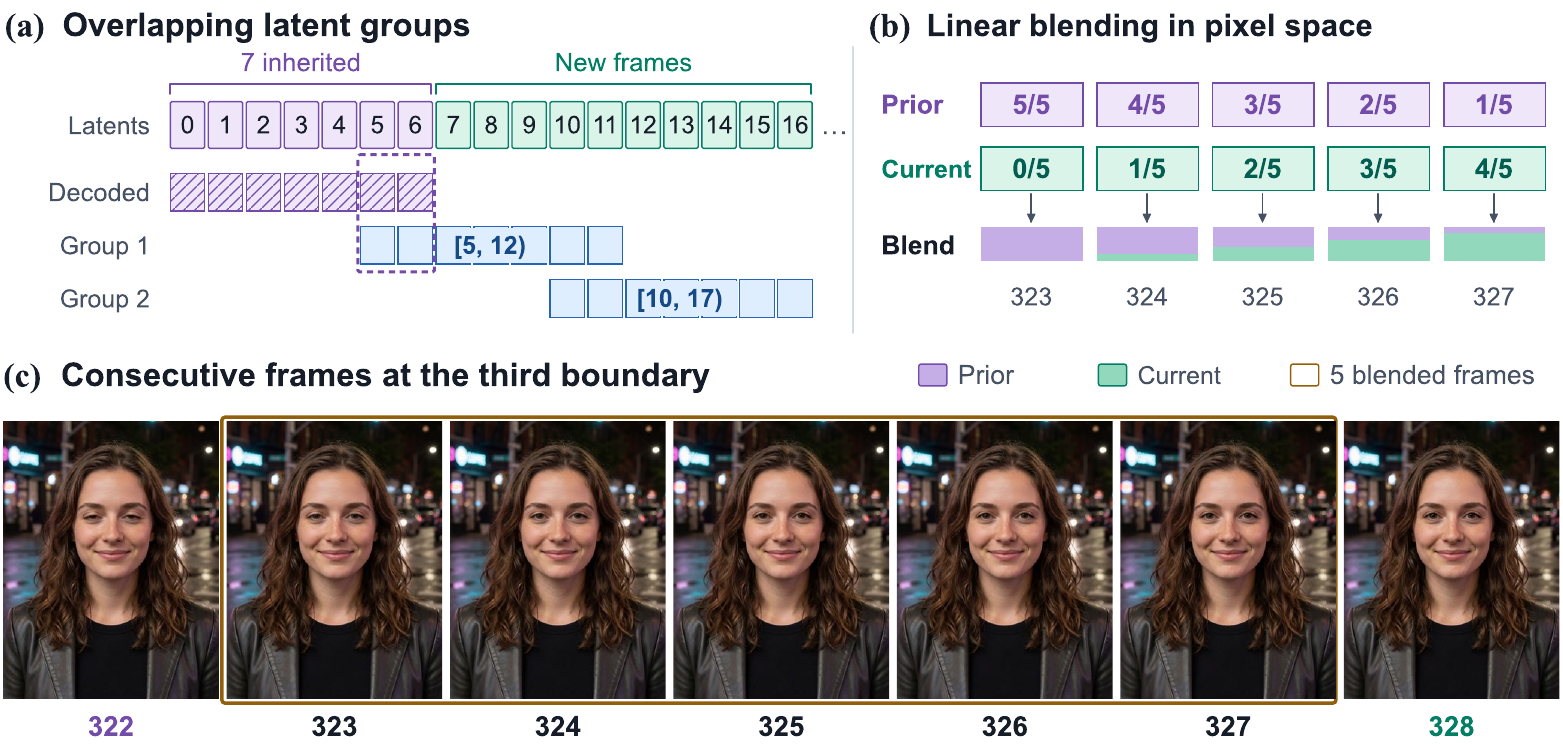}\fig{seam}{From latent overlap to the displayed transition.}{(a) Decoding skips the first five latents. (b) Complementary weights blend five output frames. (c) Identical center crops of frames 322--328 from configuration D, seed 88000. The gold outline marks frames 323--327.}

\bodyhead{Video frames per window.}
The first window releases 119 frames and caches the last five, $P_j$. Call the next window's first five frames $U_j$. We blend them as $(1-j/5)P_j+(j/5)U_j$ for $j=0,\dots,4$, round to integers, and clip to $[0,255]$. A standard continuation releases five blended and 97 new frames and caches its last five. The final window also releases the tail. For $W\ge2$ windows the total is
\begin{equation}\label{eq:frames}
 F(W)=119+102(W-2)+107=102W+22 .
\end{equation}
\bodyhead{Audio continuation.}
We retain the full audio tensor and reuse the last 37 latents per channel. When speech ends, we multiply the last 32 latents by 0.06. During continued silence, history stabilization uses strength 0.80. New audio in silent continuations uses strength 0.65. Video ablations keep this policy fixed. We check exact prefix restoration only for video.

\bodyhead{A shared timeline.}
Audio decoding uses all 207 latent frames. For $f$ frames delivered and $n$ to release, define $s(f)=\operatorname{round}(32\,000f/24)$. We take $s(f+n)-s(f)$ samples starting at $s(f)-s(f-c)$, with $c=0$ initially and $c=17$ thereafter. A standard continuation adds 136,000 samples per channel, matching $102/24=170/40=4.25$ s. The worker applies 17-frame causal deflickering on the CPU with OpenMP, lookahead audio limiting and a 15 ms cosine crossfade where a tail is available. We encode 48\,kHz stereo AAC.

\tabtitle{Latents and output samples.}{Half-open ranges are per channel and window, before resampling.}
\begin{matrixdata}{lrrrl}
\toprule
Window & Video latent indices & Decoded & Released & Audio sample interval\\
\midrule
Initial & $[0,37)$ &124&119& $[0,158\,667)$\\
Standard continuation & $[5,37)$ &107&102& $[22\,667,158\,667)$\\
Final & $[5,37)$ &107&107& $[22\,667,165\,333)$\\
\bottomrule
\end{matrixdata}
S1 and S2 each contain 14,404 video packets and 28,134 audio packets with continuous timestamps within each track. Video and audio track durations are 600.18807 and 600.18800 s. The first video packet spans an extra 21.4 ms. Equation~\eqref{eq:rtf} uses the frame count for nominal duration.
\pagesection{results}
\section{Eight-GPU publication throughput and performance ablations}\label{sec:results}
\subsection{From the first request to the last fragment}
After five warm-up windows, we reset the generation history and retain the model, reference prefix, and caches. We time one stream from its first request. At $T_g$, the final video frames and waveform are ready. At $t_j$, the local publication callback returns for media fragment $j$. For $F$ frames in $J$ fragments, we define nominal duration, real-time factor (RTF), GPU cost, and output frame rate as
\begin{equation}\label{eq:rtf}
 D=F/24,\qquad R=t_J/D,\qquad C_{\rm GPU}=8R,\qquad f_{\rm out}=F/t_J .
\end{equation}
An RTF of $R\leq1$ gives $1{:}1$ throughput over the complete stream. With all eight GPUs reserved, $C_{\rm GPU}$ measures GPU-seconds per second of media. Timing includes conditioning, four denoising steps, latent continuation, decoding, postprocessing, H.264 and AAC encoding, fMP4 muxing, and local publication. Disk archiving follows timing. The two runs used separate process launches, the same script, different seeds, and no playback throttling.
\tabtitle{Two runs of 600.167 s each.}{Each run contains 141 windows, including 66 with speech, and 301 media fragments. Times are in seconds. Close records when the output sink returns from shutdown.}
\begin{matrixdata}{lrrrrrrrr}
\toprule
Run & $t_1$ & $T_g$ & $t_J$ & Close & $D-t_J$ & $R$ & $C_{\rm GPU}$ & fps\\
\midrule
S1 & 6.634 & 594.314 & 596.061 & 596.667 & 4.105 & \textbf{0.9932} & 7.945 & 24.165\\
S2 & 6.364 & 595.015 & 596.697 & 596.948 & 3.470 & \textbf{0.9942} & 7.954 & 24.140\\
\bottomrule
\end{matrixdata}
\subsection{Fragment deadlines and startup buffering}
Let $p_j$ be the earliest presentation timestamp across both tracks of fragment $j$. We simulate playback at the nominal rate, starting $b$ seconds after the first fragment is published. Fragment $j$ arrives with a lead of $L_j=t_1+b+(p_j-p_1)-t_j$. If $\min_j L_j\ge0$, every local publication meets its playback deadline.
\par\vspace{8pt}\noindent\includegraphics[width=\linewidth]{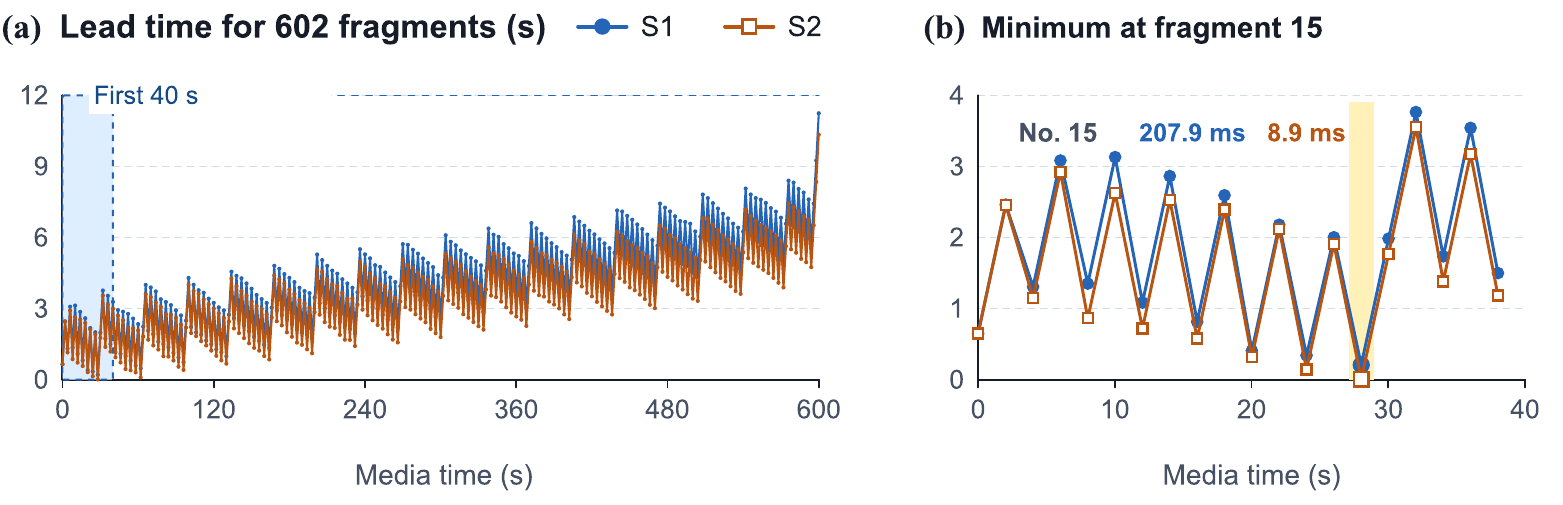}\fig{lead}{Lead time for all 602 fragments.}{Each point represents a fragment with $b=0.650$ s. The right panel shows the first 40 s. Lead time reaches its minimum at fragment 15 in both runs, at 207.9 and 8.9 ms, respectively. Zero marks the publication deadline.}
\bodyhead{How much buffer is needed?}
Of 139 standard continuation windows per run, 6 in S1 and 12 in S2 took more than 4.25 s from request to decoded video and audio. The minimum additional buffers were 442.1 and 641.1 ms. With our 650 ms setting, playback would start 7.28 and 7.01 s after the initial request. Finalization takes a larger fraction of shorter runs. All four 56.167 s runs of configuration D in Section~\ref{sec:speed} finished above an RTF of one.

\bodyhead{Sensitivity to startup delay.}
Starting immediately after the first fragment would make 5 and 10 fragments late. With 500 ms of buffering, these counts fall to 0 and 3. At 600 ms, they fall to 0 and 1. These calculations replay the measured local timestamps and exclude network jitter.
\pagesection{speed}
\subsection{Performance attribution from dense Flash attention to sparse execution}\label{sec:speed}
All configurations use the same prequantized linear layers, four sampling steps, script, and encoders. A restricts PyTorch scaled dot-product attention (SDPA) to its Flash backend. It synchronously gathers remote BF16 keys and values before concatenation. This baseline has no ring overlap. E uses dense DeCo with five segments in all 50 layers. B, C, and D keep only layers 0 and 49 dense and share a sparse mask in the other 48 layers. B transfers two full segments and C compacts them. Both wait for key scales. D, the deployed configuration, transfers the first compact payload early.
\par\vspace{8pt}\noindent\includegraphics[width=\linewidth]{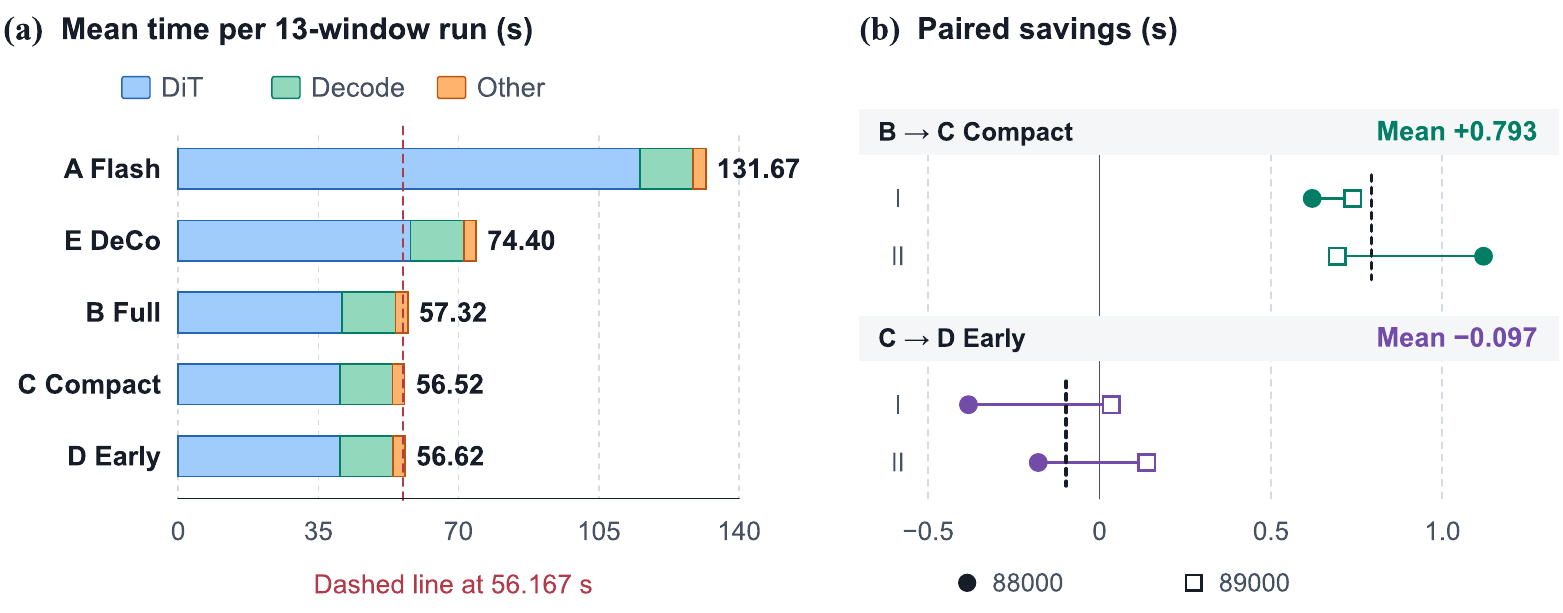}\fig{speed}{Five execution paths and two controlled comparisons.}{(a) Bars show means over four runs. Orange is elapsed time outside the measured DiT and decode stages. (b) Savings equal earlier minus later configuration time. I and II identify launch rounds, marker shapes identify seeds, and dashed black lines show paired means.}
\tabtitle{Mean stage times for 56.167 s of media.}{Each row covers two launches with two seeds each. Times are in seconds. Ready and final publication are relative to the first request. Encoding runs asynchronously. Late counts use 650 ms of extra buffering after the first fragment.}
\begin{matrixdata}{lrrrrrrr}
\toprule
Path & DiT & Decode & First & Ready & Final & $R$ & Late\\
\midrule
A\enspace Dense Flash &115.216&13.330&12.024&129.969&131.674&2.3443&108/116\\
E\enspace Dense DeCo &58.039&13.273&7.722&72.717&74.405&1.3247&99/116\\
B\enspace Full, wait &40.971&13.237&6.452&55.529&57.316&1.0205&6/116\\
C\enspace Compact, wait &40.332&13.203&6.315&54.783&56.523&1.0063&0/116\\
D\enspace Compact, early &40.347&13.212&6.356&54.838&56.620&1.0081&1/116\\
\bottomrule
\end{matrixdata}
\bodyhead{Where the time goes.}
D cuts mean time to publication by \textbf{57.0\% versus A} and \textbf{23.9\% versus E}. A to E saves 57.269 s while changing precision, layout, and kernels. E to D saves another 17.785 s through changes in sparsity, segmentation, and execution. With the mask fixed, B to C saves 0.620, 0.738, 1.120, and 0.693 s. Of the 0.793 s mean saving, 0.638 s falls within the DiT stage, including packing and indexing. D is faster than C in two of four pairs and 0.097 s slower on average.

\bodyhead{Short runs and deadlines.}
All four D runs completed decoding within the nominal duration. Final publication took 56.397--56.930 s, exceeding that duration by 0.231--0.763 s. Starting playback after the first fragment still allowed most fragment deadlines to be met. Only seed 89000 in the second launch had a late fragment, by 19.7 ms.

\bodyhead{Pairing by launch.}
Averaging the two seeds within each launch, B to C saves 0.679 and 0.907 s. C to D adds 0.174 and 0.021 s. At each seed, B, C, and D have identical hashes for the muxed files, decoded pixels, and PCM audio. A and E produce different outputs, examined in Section~\ref{sec:quality}.
\pagesection{bench}
\subsection{How much time does compact transfer save at a fixed mask?}\label{sec:bench}
Let $A_q$ be the remote key tiles used by query tile $q$. Without cross-layer caching, sending whole tiles requires at least $|\bigcup_q A_q|$ tiles per direction, whereas compute scales with $\sum_q|A_q|$. We independently enumerated both lengths and four $(r,h)$ settings. The default layout's 954 branch index rows recover all 35,246 tile pairs. For each of the 8,877 remote pairs, both transfer layouts address the same source tokens.
\tabtitle{Static ablation at 40,574 tokens.}{Tile pairs are per head in both directions. Unique tiles used and sent are per GPU pair. Shrinking the radius saves computation. A transfer can be dropped only after the last reference to a tile disappears.}
\begin{matrixdata}{rrrrrr}
\toprule
Radius $r$ & Band $h$ & All pairs & Remote pairs & Tiles used & Tiles sent\\
\midrule
4 &4&35\,246&8\,877&106&106\\
3 &4&31\,330&8\,396&106&106\\
2 &4&27\,288&8\,028&90&106\\
2 &2&27\,064&7\,804&74&74\\
\bottomrule
\end{matrixdata}
\bodyhead{Microbenchmark.}
Each GPU receives standard normal BF16 queries, keys, and values of shape $[14,N/2,128]$ with seed 5209. We warm up four sparse paths and a dense DeCo reference for ten calls each. We rotate and reverse the order across rounds. A round times 24 calls per configuration with all eight GPUs synchronized at either end. The interval runs from input transposition through the merge, including packing and copies and excluding projection and graph capture.
\par\vspace{8pt}\noindent\includegraphics[width=\linewidth]{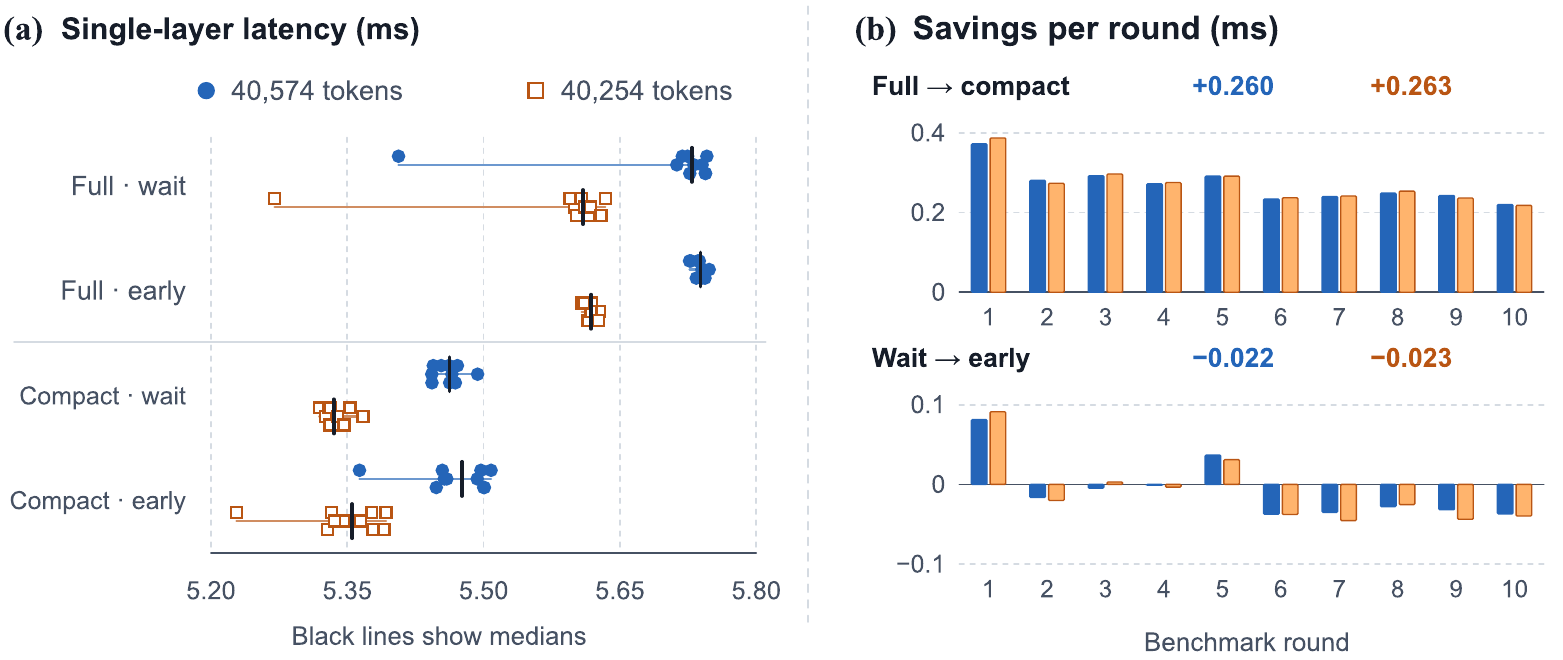}\fig{f10}{Ten paired rounds of single-layer attention on eight GPUs.}{(a) Each point averages 24 calls. (b) Bars show paired time savings in each round. Numbers give medians across rounds. The layout comparison uses early transfer. The timing comparison uses the compact layout.}

\bodyhead{Latency.}
With early transfer at $N=40\,574$, median latency falls from 5.739 to 5.476\,ms. The median of the paired percentage reductions is 4.54\%. The second and ninth ordered values are 4.08\% and 5.09\%. Without reference audio, the median reduction is 4.69\%. Both lengths improve in all ten rounds. When waiting for scales, the reductions are 4.76\% and 4.90\%, with nine faster rounds per length.

\bodyhead{Data movement and arithmetic.}
By Eq.~\eqref{eq:pack}, bidirectional P2P requests per GPU pair and sparse layer fall from 135,352,112 to 44,922,928 bytes, a \textbf{66.81\%} reduction. Both paths evaluate the same 35,246 tile pairs. Tensor Core work is unchanged, and some transfers overlap with computation.

\bodyhead{Numerical checks.}
On each GPU, all four sparse paths yield byte-identical BF16 outputs at each length. Against explicit FP32 softmax with the same mask, aggregate relative $\ell_2$ errors are 0.1256 and 0.1255 over eight rows per GPU and all heads. With a shared seed, the 64 rows per length yield only 16 distinct summaries, limiting the check for peer addressing errors.
\pagesection{trace}
\subsection{Device timelines and exposed copy time}\label{sec:trace}
We profiled two continuation windows with Nsight Systems. The host DiT interval covers the full sampling function marked by NVTX. For each GPU, let $K$ and $P$ be the unions of the main process's kernel and copy intervals, respectively. We compute $|K|+|P|-|K\cup P|$ for their overlap and average over eight GPUs.
\tabtitle{Two instrumented windows.}{Times in ms. Attention covers the main kernels and GEMM the block-scaled operations. All copies includes device-local and unpaired transfers. Host and GPU times overlap.}
\begin{matrixdata}{lrrrrrr}
\toprule
&\multicolumn{3}{c}{Host elapsed time}&\multicolumn{3}{c}{Mean kernel time per GPU}\\
\cmidrule(lr){2-4}\cmidrule(l){5-7}
Window & Total & DiT & VAE & Attention & GEMM & All DiT\\
\midrule
Silence &4379.0&3228.3&1046.4&810.1&751.2&2120.3\\
Speech &4284.7&3181.5&1035.8&826.0&751.9&2141.1\\
\midrule
&\multicolumn{6}{c}{Mean DiT copy and overlap times per GPU}\\
\cmidrule(l){2-7}
Window & Within group & Paired & All copies & With kernels & Copy only & Overlap\\
\midrule
Silence &511.2&93.1&610.8&445.5&165.3&72.9\%\\
Speech &511.7&93.4&611.6&452.8&158.8&74.0\%\\
\bottomrule
\end{matrixdata}
\par\vspace{8pt}\noindent\includegraphics[width=\linewidth]{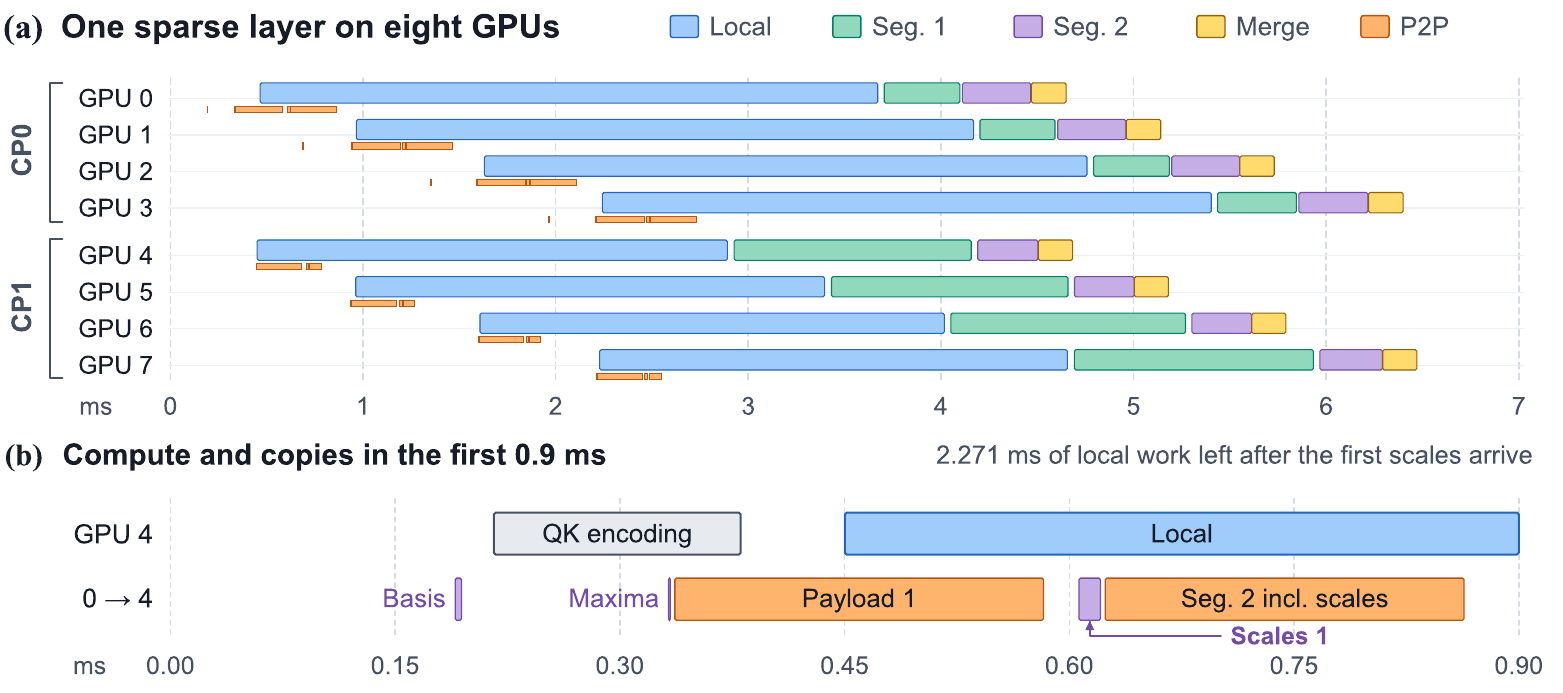}\fig{trace}{Nsight timeline of a sparse layer during speech.}{Time zero is 342.400 ms into the DiT interval. (a) Upper lanes show the three branches and merge. Lower lanes show outgoing peer copies. (b) GPU 4 and transfers from GPU 0 in detail.}

\bodyhead{Why sending earlier has little effect.}
We matched 1,536 sparse calls per window to incoming copies by destination GPU. First-segment scale copies finished before the local kernel by at least 1.018 ms in silence and 1.897 ms in speech. A separate synthetic benchmark timed both compact schedules at both lengths using same-device events. Across 20 calls per setting on eight GPUs, all 640 receiver observations showed the first segment ready at least 1.78 ms early. Thus Eq.~\eqref{eq:ready} gives zero wait for the first transfer in these samples. The corresponding windows without tracing took 4.178 and 4.214 s.

\bodyhead{Reconciling requested bytes with the trace.}
In a speech window, one GPU pair requests $B_s=44\,922\,928$ bytes in a sparse layer and $B_d=135\,354\,416$ in a five-segment dense layer. Its extra alignment costs 2,304 bytes versus two segments. Four pairs over four steps give $16(48B_s+2B_d)=38.832$\,GB, 64.14\% below the 108.282\,GB with full two-segment transfers. The attention ranges contain 38.832 and 37.989\,GB of copy requests for speech and silence, respectively, matching the layouts. Speech also incurs 224.267\,GB of within-group P2P copies. The paired column includes other copies between those endpoints.
\pagesection{budget}
\subsection{When does compaction change the generation rate?}
For each short run, let $g_i$ be the time at which window $i$ finishes decoding, numbered from one. The eleven ordinary intervals $g_i-g_{i-1}$, $i=2,\ldots,12$, exclude startup and the final flush. They include time spent submitting the preceding output. Each interval supplies 4,250 ms of media.
\par\vspace{8pt}\noindent\includegraphics[width=\linewidth]{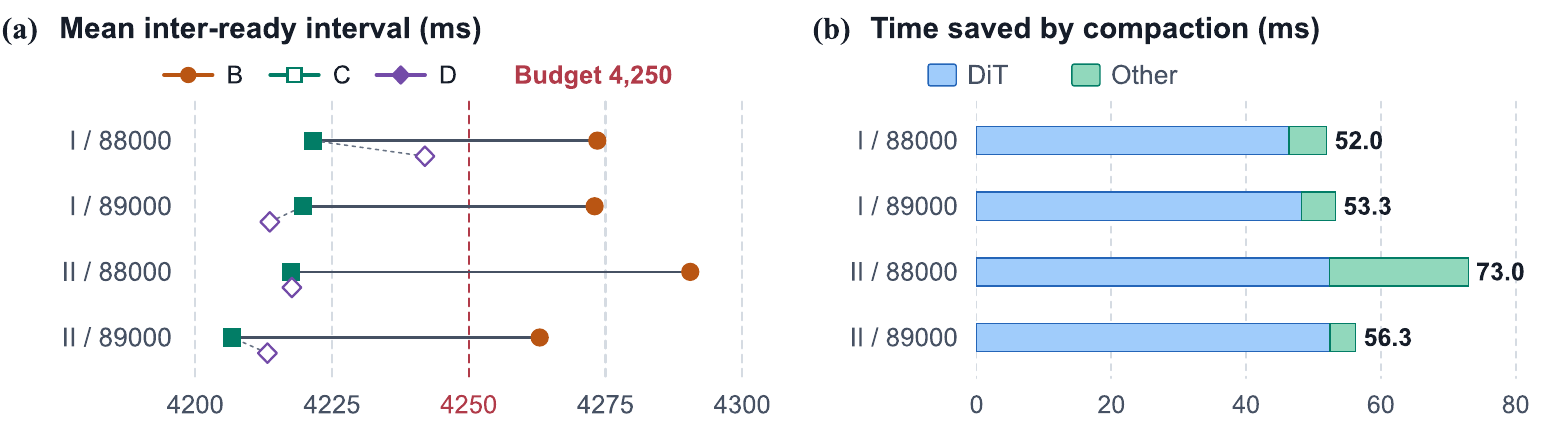}\fig{pace}{Four matched runs at a fixed mask.}{(a) Each point is one run mean. I and II are launch rounds. (b) B minus C, with DiT time separated from the remaining change in the interval.}
Full transfer B averages 4,275.00 ms. Compaction C reduces this to 4,216.38 ms, saving 58.62 ms, including 49.86 ms in the DiT. All four B means exceed the budget and all four C means fall below it. The saving averages 59.34 ms in speech and 57.76 ms in silence. Early transfer D averages 4,221.62 ms. Only D has a ten-minute publication trace.

\subsection{Amortizing startup and finalization}
For the full run, include the final interval in $\bar t=(T_g-g_1)/(W-1)$. Then
\begin{equation}
 D-t_J=(W-1)(4.25-\bar t)+124/24-g_1-(t_J-T_g).
\end{equation}
By Eq.~\eqref{eq:frames}, the interval savings must cover startup and publication after decode.
\tabtitle{Time budget for the deployed configuration.}{All times are in seconds. D averages four short runs. Accrued time is $(W-1)(4.25-\bar t)$, and finalization takes $t_J-T_g$. Values use unrounded timestamps.}
\begin{matrixdata}{lrrrrrr}
\toprule
Run & Windows & $g_1$ & $\bar t$ & Accrued & Finalization & Final margin\\
\midrule
D &13&4.222&4.2180&0.384&1.783&$-0.453$\\
S1 &141&4.263&4.2146&4.949&1.748&$+4.105$\\
S2 &141&4.246&4.2198&4.231&1.682&$+3.470$\\
\bottomrule
\end{matrixdata}
The final margins amount to just 0.68\% and 0.58\% of the respective stream durations. The same execution path can therefore fall just short of real time over 13 windows and sustain real-time throughput over 141.
\par\vspace{8pt}\noindent\includegraphics[width=\linewidth]{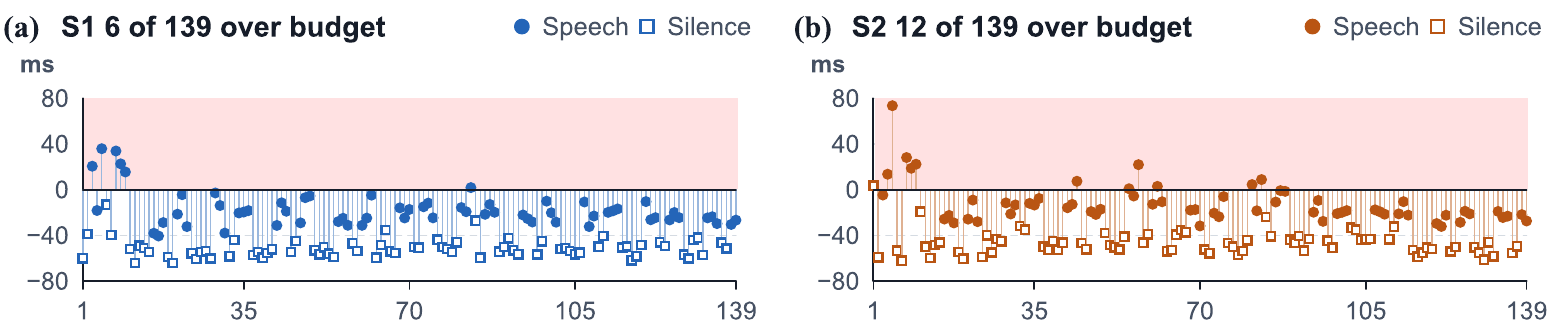}\fig{variation}{Variation across standard continuation windows.}{The horizontal axis indexes continuations. The vertical axis shows request-to-ready time minus 4,250 ms. Pink marks times over budget. Both panels exclude the initial and final windows.}

The 140 transitions that amortize startup also feed generated history back into the model 140 times. We next test what accumulates in that history.
\pagesection{long}
\section{Long-horizon drift and audiovisual quality}\label{sec:quality}
\subsection{Do gains in the new region extend to the tail?}
Our $2\times2$ ablation toggles history correction $C$ (first digit) and output correction $G$ (second digit). We run all four settings for six windows in two scenes and for 141 windows in the English street scene. Each comparison holds the initial window, per-window seeds, and script fixed. Initial audio and video hashes match across settings. For the first continuation, the video latents entering $G$ match whenever $C$ is fixed. The original video prefix is restored bit for bit at all 600 boundaries across these runs.

\bodyhead{Position-matched comparisons.}
We compare the 30 new latent frames and their seven-frame tail in Eq.~\eqref{eq:recur} to the last 30 and last seven frames of the first window, respectively. Let $\Sigma=XX^\top/M$ and let $R_c$ be the correlation matrix obtained by normalizing by channel standard deviations. For $A\in\{\Sigma,R_c\}$, define the relative distance to reference $X_0$ as
\begin{equation}\label{eq:dist}
 d_A(X)=\frac{\|A(X)-A(X_0)\|_F}{\|A(X_0)\|_F}.
\end{equation}
Correlation distance reduces sensitivity to channel amplitude. We measure outputs before the next application of $C$ and noise injection. Means exclude the initial window and include the final window, whose tail is never reused. Motion and lighting also affect these distances.
\par\vspace{8pt}\noindent\includegraphics[width=\linewidth]{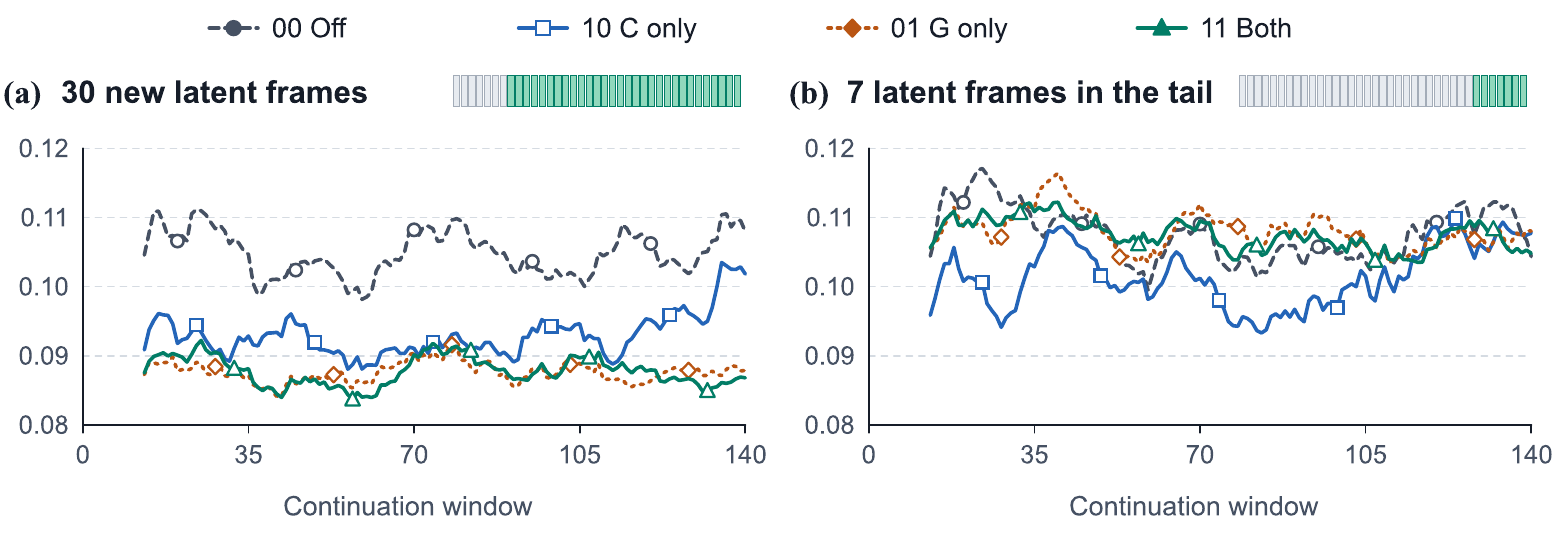}\fig{drift}{Covariance distance over ten minutes.}{Strips identify the measured region within 37 latent frames. Each point averages the trailing 13 windows, one script cycle. The panels share a vertical scale and use position-matched references. The table reports direct means over 140 continuation windows.}
\tabtitle{History and output correction over 141 windows.}{The first two metrics are covariance distances. Latent change is the mean absolute difference between adjacent new latents. Identity is SFace cosine similarity to the reference portrait.}
\begin{matrixdata}{lrrrrrr}
\toprule
$CG$ & New 30 & Tail 7 & Tail 7 corr. & Latent change & Identity & Laplacian var.\\
\midrule
00 &0.10536&0.10738&0.08696&0.2917&0.8256&75.09\\
10 &0.09330&0.10126&0.08132&0.2911&0.8250&78.93\\
01 &0.08769&0.10832&0.08090&0.2867&0.8229&68.63\\
11 &0.08778&0.10762&0.08018&0.2868&0.8206&69.03\\
\bottomrule
\end{matrixdata}
From 00 to 11, covariance distance over the new region falls by 16.7\%, and tail correlation distance falls by 7.8\%. Yet tail covariance distance increases by 0.00024. Using $C$ alone gives the smallest tail covariance distance. A post hoc split by script reveals opposing shifts from 00 to 11. The mean rises from 0.12290 to 0.12741 in 66 speech windows and falls from 0.09353 to 0.08997 in 74 silent windows. Excluding the final window still gives a slight increase overall, from 0.107490 to 0.107553.

\bodyhead{Changes in dynamics and texture.}
With both corrections, latent change drops by 1.7\% and Laplacian variance by 8.1\%. Weaker motion or texture could reduce statistical distances. We next vary the reference at fixed input to $G$.
\pagesection{cycles}
\subsection{Why a smaller average drift can miss the feedback state}
The new region contains 30 latent frames. Only its final seven enter the next window. To test whether averaging hides a persistent difference, we split continuations 1 through 130 into ten disjoint blocks. Each block spans a complete script cycle with six speech and seven silent windows. The last ten continuations remain in the full-trajectory means.
\par\vspace{8pt}\noindent\includegraphics[width=\linewidth]{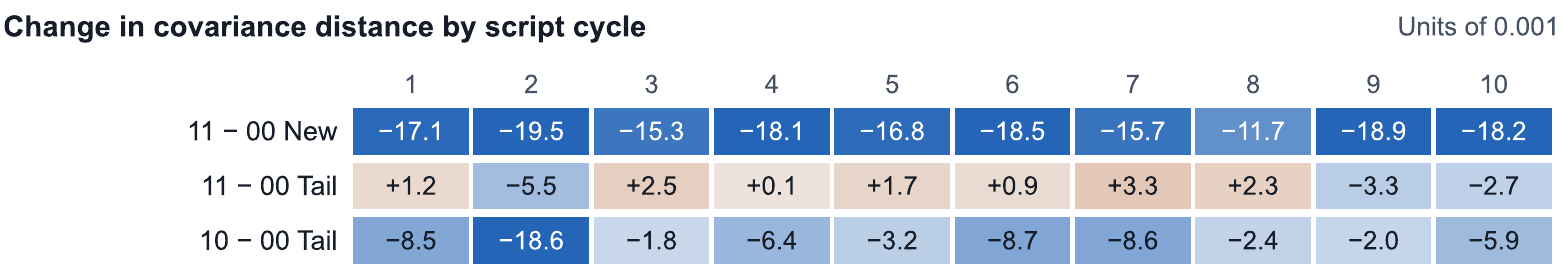}\fig{cycles}{Within-stream contrasts over ten complete cycles.}{Each column compares the same script positions. Blue indicates a decrease relative to 00 and orange an increase. The entries are differences multiplied by 1,000. These cycles share a recurrent history.}

Joint correction reduces new-region covariance distance in all ten cycles. Tail distance falls in three. Within the same ten cycles, it falls in two speech subsets and eight silent subsets. History correction alone reduces tail distance in every cycle. Adding output correction to that history path raises it in nine of ten. This reversal motivates a closer look at the statistic being optimized.

\bodyhead{Separating amplitude from dependence.}
Suppose an output correction applies a positive diagonal gain $A$ and a channel offset that are constant across time and space. Let $D$ contain the channel standard deviations. After centering,

\[
 \Sigma'=A\Sigma A,\qquad D'=AD,\qquad
 (D')^{-1}\Sigma'(D')^{-1}=D^{-1}\Sigma D^{-1}.
\]

A gain estimated from all 30 frames can thus improve the tail covariance statistic without changing the tail correlation matrix. This holds even though the tail is a strict subset of the region used to estimate the gain.
\tabtitle{Fixed-input replay of 80 archived tensors.}{Two scenes, eight checkpoints per scene and five continuations per checkpoint. Each row except Raw includes mean correction. P, F and S denote principal-component, spectral and scale control. N uses only the narrowband part of F.}
\begin{matrixdata}{lrrrr}
\toprule
Operation & EN cov. & EN corr. & ZH cov. & ZH corr.\\
\midrule
Raw & 0.20164 & 0.15951 & 0.17869 & 0.16731\\
S & 0.17343 & 0.15951 & 0.16731 & 0.16731\\
P + S & 0.17206 & 0.15657 & 0.16671 & 0.16670\\
P + N + S & 0.17206 & 0.15657 & 0.16670 & 0.16670\\
P + F + S & 0.17213 & 0.15692 & 0.16599 & 0.16691\\
\bottomrule
\end{matrixdata}

The replay uses an earlier calibration with scale range $[0.99,1.05]$ and aggregate component threshold 16.5. We vary three switches on the same tensors without feeding the output back. Across all 320 matched scale toggles, the largest change in correlation distance is $1.76\times10^{-9}$. Mean and scale control alone recover 95.6\% and 89.6\% of the full covariance reduction in English and Mandarin. Whether the next denoising step benefits also depends on which part of the first window supplies the reference.
\pagesection{replay}
\subsection{Aligning the correction reference with the feedback tail}\label{sec:replay}
With both corrections enabled, the new region moves closer to the first window in both six-window scenes. Tail covariance distance rises from 0.1073 to 0.1121 on the street but falls from 0.0790 to 0.0715 on the beach. By default, $G$ targets the beginning of the first window, whereas the next window inherits the end of its predecessor. Different statistics at these positions could explain the discrepancy.
\tabtitle{Six-window comparisons.}{Each cell averages five continuations. The interaction $d_{11}-d_{10}-d_{01}+d_{00}$ uses unrounded values. Negative values indicate a greater joint decrease than the sum of separate decreases.}
\begin{matrixdata}{llrrrrr}
\toprule
Scene & Region & 00 & 10 & 01 & 11 & Interaction\\
\midrule
EN street & New &0.1214&0.0977&0.0931&0.0914&0.02202\\
 & Tail &0.1073&0.0981&0.1095&0.1121&0.01173\\
ZH beach & New &0.0630&0.0512&0.0526&0.0485&0.00774\\
 & Tail &0.0790&0.0734&0.0791&0.0715&$-0.00210$\\
\bottomrule
\end{matrixdata}
\bodyhead{Varying only the evaluation reference.}
We take 20 continuations from 01 and 11 across both scenes. We compare the recorded tensors before and after $G$ for the same denoising result. Relative to the first seven frames of the initial window, covariance distance falls in 20/20 cases for both the new region and the tail. With position-matched references, it falls in 17/20 for the new region and only 4/20 for the tail.
\par\vspace{8pt}\noindent\includegraphics[width=\linewidth]{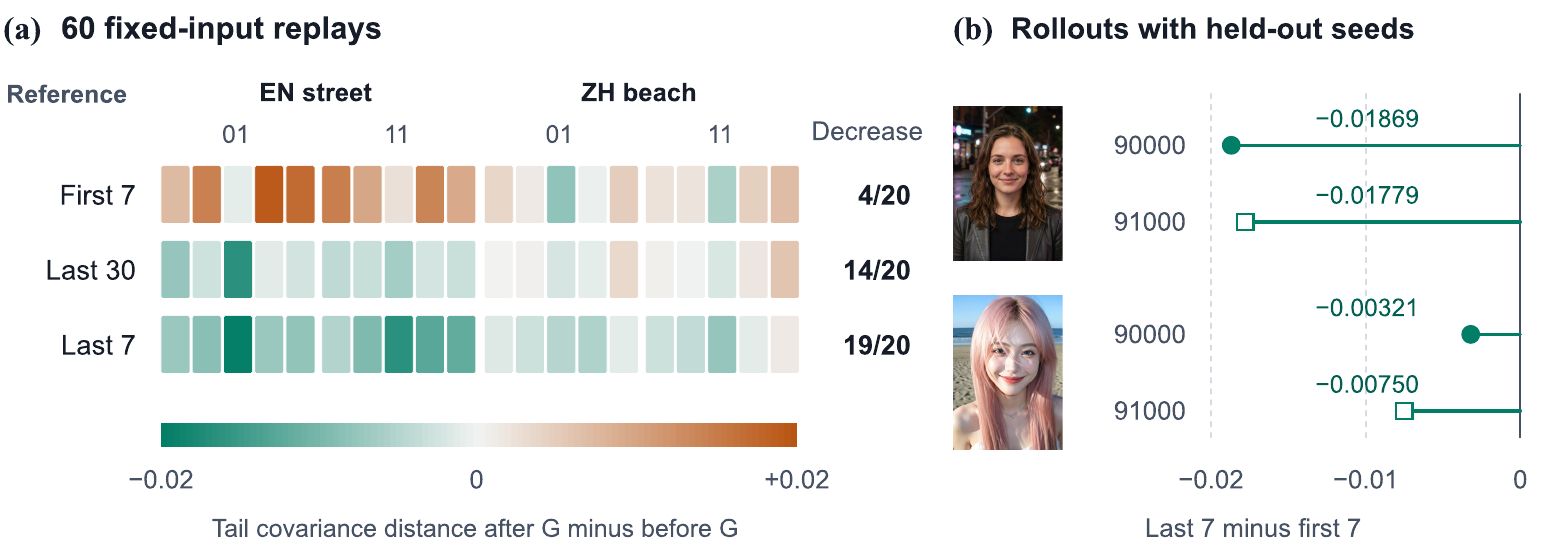}\fig{replay}{Fixed-input replays and recurrent rollouts.}{(a) Each row applies a different reference for $G$ to the same 20 inputs. Tail distances use the last seven latents of the initial window. Green indicates a decrease. (b) Portraits identify the two scenes. Each point pairs two six-window rollouts with the same seed.}
\bodyhead{Changing the correction itself.}
We keep the 20 inputs fixed and evaluate against the initial window's last seven frames. Using the last 30 frames as the reference for $G$ reduces tail distance in 14/20 cases. Using the last seven reduces it in 19/20, with correction and evaluation now sharing the same target. Replay isolates the immediate term in Eq.~\eqref{eq:prop}.

We then run both scenes with held-out seeds 90000 and 91000. In all four pairs, the first continuation matches before $G$, and all 40 prefixes pass the writeback check. The last-seven reference reduces tail distance in every pair. New-region distance and identity similarity each rise in two pairs and fall in two.
\tabtitle{Paired changes after switching the reference for $G$.}{Last seven minus first seven, averaged over five continuations. Ten-minute runs use the first seven.}
\begin{matrixdata}{lrrrrrr}
\toprule
Scene & Seed & New cov. & Tail cov. & Tail corr. & Latent change & Identity\\
\midrule
EN &90000&$+0.00050$&$-0.01869$&$+0.00176$&$+0.00335$&$-0.00125$\\
EN &91000&$-0.00885$&$-0.01779$&$-0.00219$&$+0.00140$&$-0.00394$\\
ZH &90000&$+0.00411$&$-0.00321$&$-0.00342$&$+0.00127$&$+0.00146$\\
ZH &91000&$-0.00177$&$-0.00750$&$-0.00310$&$+0.00075$&$+0.00106$\\
\bottomrule
\end{matrixdata}
\pagesection{gating}
\subsection{Step-gated dual anchoring for fixed cameras (Y3)}\label{sec:gating}
Matching latent statistics leaves the spatial layout of a scene unconstrained. A portrait identifies the subject but says little about the room. Reusing the first generated frame helps retain that room. Applying it while the next trajectory is still forming can also pull the subject back toward the original pose. We separate these roles by denoising step.
\par\vspace{8pt}\noindent\includegraphics[width=\linewidth]{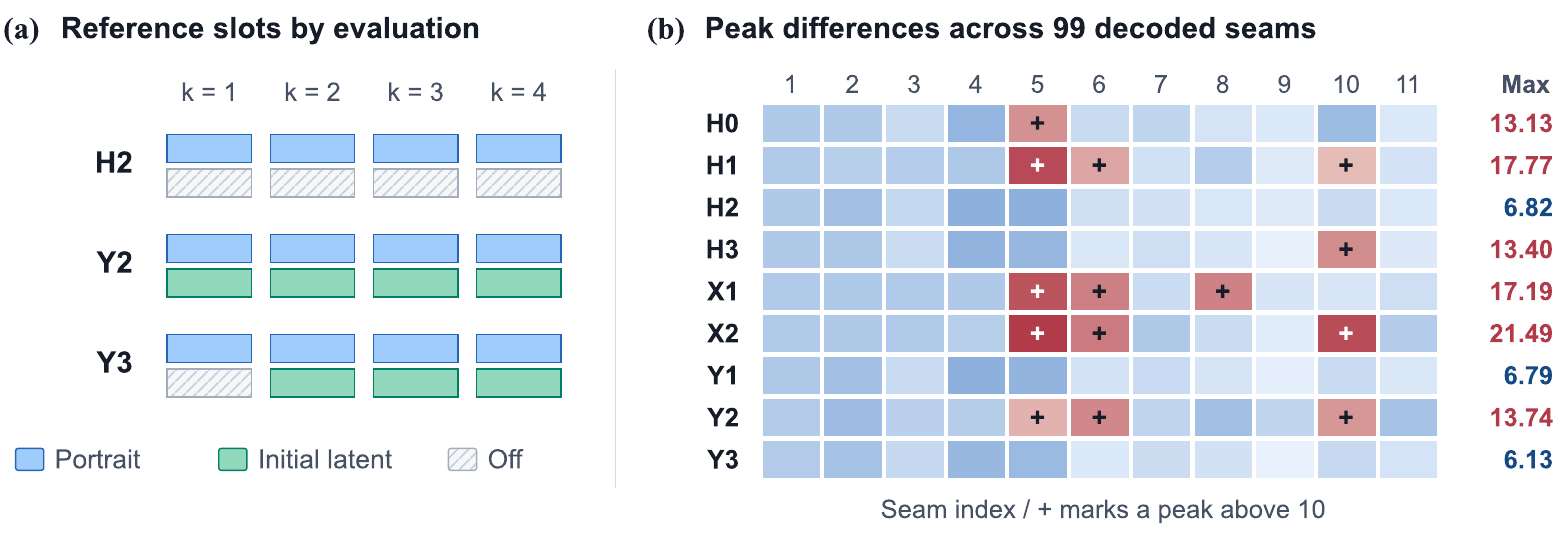}\fig{gating}{When to expose the scene reference.}{(a) Blue denotes the portrait and green the first latent frame of the initial window. (b) Independent scans on archived H.264 outputs. Each cell is the largest adjacent-frame RGB difference in a 17-frame neighborhood. Warm cells exceed 10 on an 8-bit scale.}

\bodyhead{A soft visual reference.}
On the first evaluation, Y3 attends to the portrait alone. On evaluations two through four, it adds the initial scene latent as a second clean visual reference. At $768\times1{,}024$ this changes the reference count from 768 to 1,536 tokens. Both layouts reuse one text and image embedding. The second reference enters attention without overwriting the generated background. The release timing runs use the single-reference layout throughout.
\tabtitle{Nine fixed-camera policies, 12 windows each.}{Peak and jump counts use the original boundary scan at 11 seams. Corner and union are background SSIM over two masks. Band is the relative banding statistic. Portrait is final-window SFace. PC constrains minor principal components and BG blends background coordinates.}
\begin{matrixdata}{llrrrrrr}
\toprule
ID & Policy & Peak & Jumps & Corner & Union & Band & Portrait\\
\midrule
H0 & Single & 13.09 & 1 & 0.882 & 0.720 & 1.85 & 0.862\\
H1 & Dual & 17.74 & 3 & 0.978 & 0.774 & 1.91 & 0.847\\
H2 & Single + PC & 6.80 & 0 & 0.892 & 0.724 & 1.78 & 0.861\\
H3 & KV EMA & 13.40 & 1 & 0.926 & 0.730 & 1.68 & 0.860\\
X1 & Dual + text & 17.21 & 3 & 0.940 & 0.736 & 1.56 & 0.868\\
X2 & Dual + BG & 21.43 & 3 & 0.965 & 0.760 & 1.85 & 0.880\\
Y1 & Single + BG & 6.71 & 0 & 0.935 & 0.754 & 1.79 & 0.877\\
Y2 & Dual + PC & 13.69 & 3 & 0.979 & 0.784 & 1.83 & 0.852\\
Y3 & Gated dual & 6.07 & 0 & 0.968 & 0.769 & 1.45 & 0.867\\
\bottomrule
\end{matrixdata}

Among the three policies with no jumps, Y3 has the highest corner SSIM and the lowest banding ratio. H2 reaches 0.892 corner SSIM with a single anchor. Y2 reaches 0.979 but crosses the jump threshold three times. Y3 retains 0.968 and stays below the threshold at every seam.

Y2 and Y3 use the same minor-component energy target (18.5). Gating reduces the peak from 13.69 to 6.07, while peak memory rises from 13.91 to 15.94 GiB. Their INT8 attention paths take 5.669 and 5.610 s per window in the DiT.

The independent scan takes the maximum mean absolute RGB change over offsets $-2$ through $+14$. The rescan shifts Y3's peak from 6.07 to 6.13. The jump count agrees for all nine policies. This experiment uses a fixed camera and an earlier adapter. For a deliberate scene cut, the planner can remove the scene reference.
\pagesection{quality}
\subsection{Rendered outputs and the scope of perceptual measures}
We return to the single-reference timing runs in Section~\ref{sec:speed}. Changes in attention can still lead to different facial expressions, mouth movements, and background details. We align the three outputs by media time and separately verify full-stream hashes for the transfer ablations.
\par\vspace{8pt}\noindent\includegraphics[width=\linewidth]{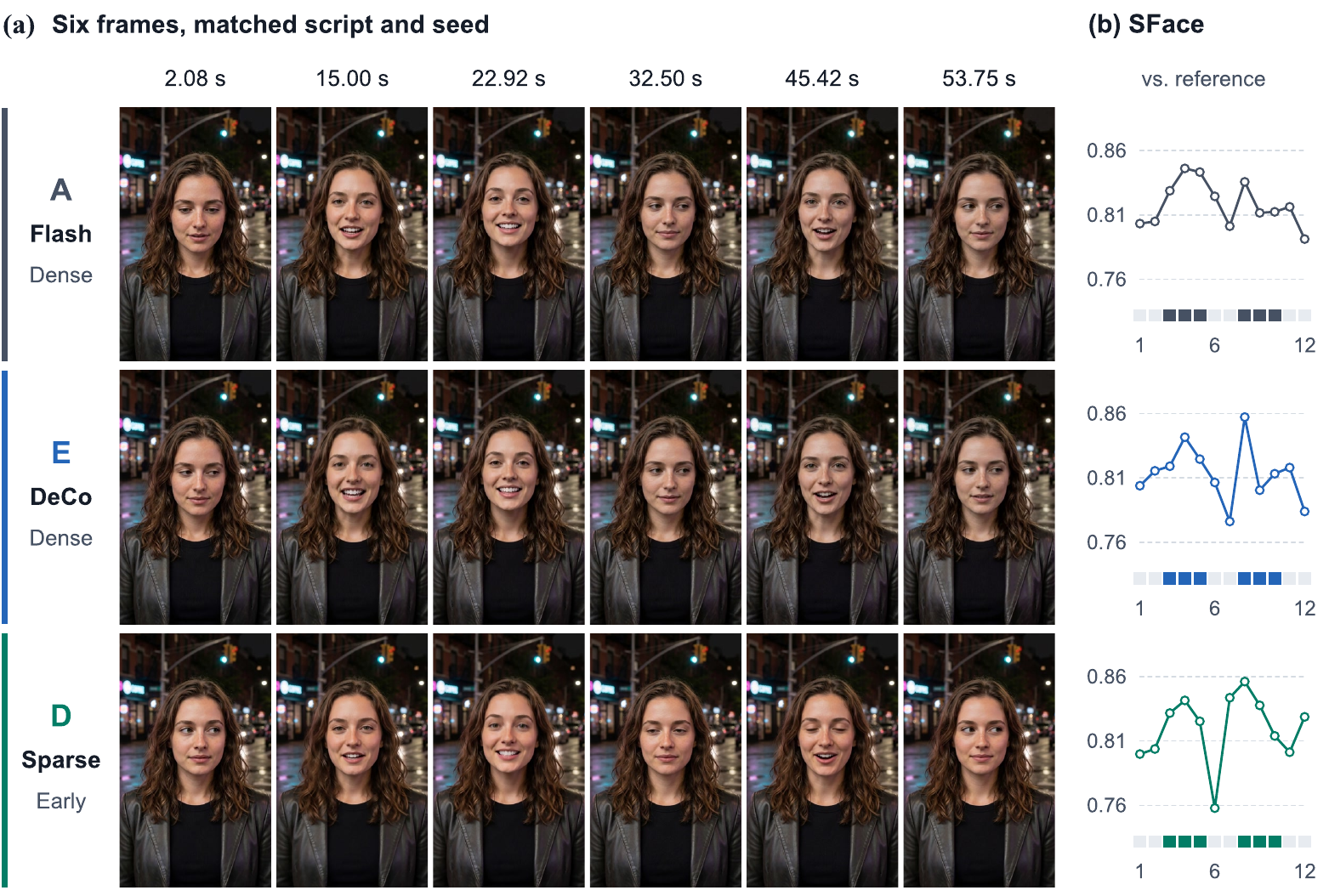}\fig{quality}{Rendered frames and identity similarity under a matched script.}{(a) English street scene, seed 88000, sampled at zero-based frames 50, 360, 550, 780, 1,090, and 1,290. B, C, and D produce byte-identical outputs. (b) Each SFace point averages eight samples in one continuation window. Dark ticks mark speech.}
\tabtitle{Descriptive measures for 13-window outputs.}{Each path uses two seeds, weighted equally. Relaunching with the same seed reproduces the same file hash. Boundary excess uses 8-bit channel values. RMS is the root-mean-square audio amplitude in speech windows.}
\begin{matrixdata}{lrrrrr}
\toprule
Path & Portrait & Initial window & Laplacian var. & Boundary excess & Speech RMS\\
\midrule
A &0.8190&0.8596&60.24&$-0.537$&0.0637\\
E &0.8150&0.8556&60.98&$-0.458$&0.0620\\
B, C, D &0.8225&0.8674&68.69&$-0.293$&0.0653\\
\bottomrule
\end{matrixdata}
\bodyhead{Measurements.}
We sample eight frames per window at 12-frame intervals starting at offset 8. We compute cosine similarity between SFace~\cite{sface} features and either the reference portrait or the mean embedding of the initial window. Exactly one face was detected at all 96 continuation samples in each clip. We measure texture with the variance of the grayscale Laplacian.

Let $D_k$ be the mean absolute pixel difference between frames $k$ and $k-1$, and let $T_b$ average $D_{b-2}$ through $D_{b+2}$. At boundary $b=119+102i$, we report $T_b-(T_{b-51}+T_{b+51})/2$. A negative value means the transition changes less than its nearby controls. RMS uses a half-second audio segment at each sample.

A and D differ by only 0.0035 in similarity to the portrait but by 8.45 in Laplacian variance. Sharp edges and high-frequency noise can both raise this variance. These measures do not establish perceptual equivalence. We therefore evaluate the encoded speech separately.
\pagesection{speech}
\subsection{Speech fidelity in the published streams}
How accurately can we recover the script after repeated continuation? We decode the archived stereo AAC tracks, group adjacent speech windows and compare unprompted Whisper transcripts~\cite{whisper} against the supplied lines. The 42 core runs yield 27 distinct files. We score each file once, including a single copy of the identical S1 and long 11 outputs.
\par\vspace{8pt}\noindent\includegraphics[width=\linewidth]{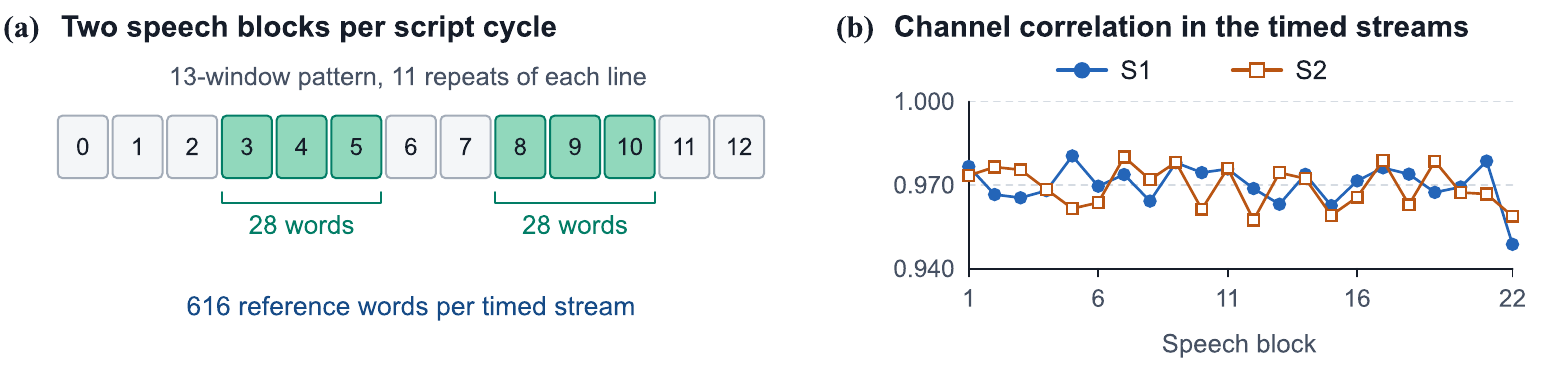}\fig{speech}{Speech timing and stereo correlation.}{(a) Each timed run contains 11 occurrences of each three-window speech block. (b) Pearson correlation between left and right samples in the 22 blocks per stream.}
\tabtitle{Offline speech evaluation.}{The groups correspond to the 13-window speed comparison, 141-window runs and six-window correction or reference tests. Units are words for English (EN) and characters for Mandarin (ZH). Exact means zero edits after normalization.}
\begin{matrixdata}{lrrrrrr}
\toprule
Path & Files & Blocks & Edits / units & Error & Exact blocks & Median $\rho$\\
\midrule
A & 2 & 4 & 0 / 112 & 0.00\% & 4 / 4 & 0.9771\\
E & 2 & 4 & 0 / 112 & 0.00\% & 4 / 4 & 0.9731\\
B / C / D & 2 & 4 & 0 / 112 & 0.00\% & 4 / 4 & 0.9750\\
\midrule
00 & 1 & 22 & 0 / 616 & 0.00\% & 22 / 22 & 0.9708\\
10 & 1 & 22 & 0 / 616 & 0.00\% & 22 / 22 & 0.9699\\
01 & 1 & 22 & 0 / 616 & 0.00\% & 22 / 22 & 0.9707\\
11 = S1 & 1 & 22 & 0 / 616 & 0.00\% & 22 / 22 & 0.9706\\
S2 & 1 & 22 & 0 / 616 & 0.00\% & 22 / 22 & 0.9702\\
\midrule
EN / C,G & 4 & 8 & 0 / 148 & 0.00\% & 8 / 8 & 0.9725\\
EN / Ref & 4 & 8 & 0 / 148 & 0.00\% & 8 / 8 & 0.9697\\
ZH / C,G & 4 & 8 & 2 / 248 & 0.81\% & 6 / 8 & 0.9865\\
ZH / Ref & 4 & 8 & 0 / 248 & 0.00\% & 8 / 8 & 0.9875\\
\bottomrule
\end{matrixdata}

\bodyhead{Script fidelity.}
Both ten-minute streams match the transcript in all 44 blocks, covering 1,232 word occurrences. Across the 19 English files the word error rate is 0/3,712. Across the eight Mandarin files the character error rate is 2/496 (0.40\%). Both discrepancies involve the same omitted rhotic suffix in the last block of the beach script, once in 00 and once in 11. Recognition and pronunciation can both affect this result.

\bodyhead{Interpretation.}
The timed script repeats six English lines. Repetition tests whether the same words remain recoverable over time, with little lexical diversity. The blockwise correlation $\rho$ measures shared channel content and can also approach one for dual mono. Neither statistic measures lip synchronization, vocal identity or listener preference.
\pagesection{memory}
\section{Single-GPU rendering under a memory budget}\label{sec:memory}
\subsection{Curve-AdaLN and stage-level memory reuse}
The eight-GPU system keeps the denoiser and both decoders resident. On one GPU they compete for memory, so we separate generation and decoding in time. We use the rank-eight Curve-AdaLN representation available for H3~\cite{pruned,wan}. All 50 layers share the eight coordinates $c(t)$, linearly interpolated from one $1{,}025\times8$ table. Each layer has its own projection and bias, giving $m_\ell(t)\simeq\mu_\ell+U_\ell c(t)$. Modulation storage falls from 24.23 GiB to 74 MiB, a reduction by a factor of \textbf{335}. It can remain resident while larger stages trade places.
\par\vspace{8pt}\noindent\includegraphics[width=\linewidth]{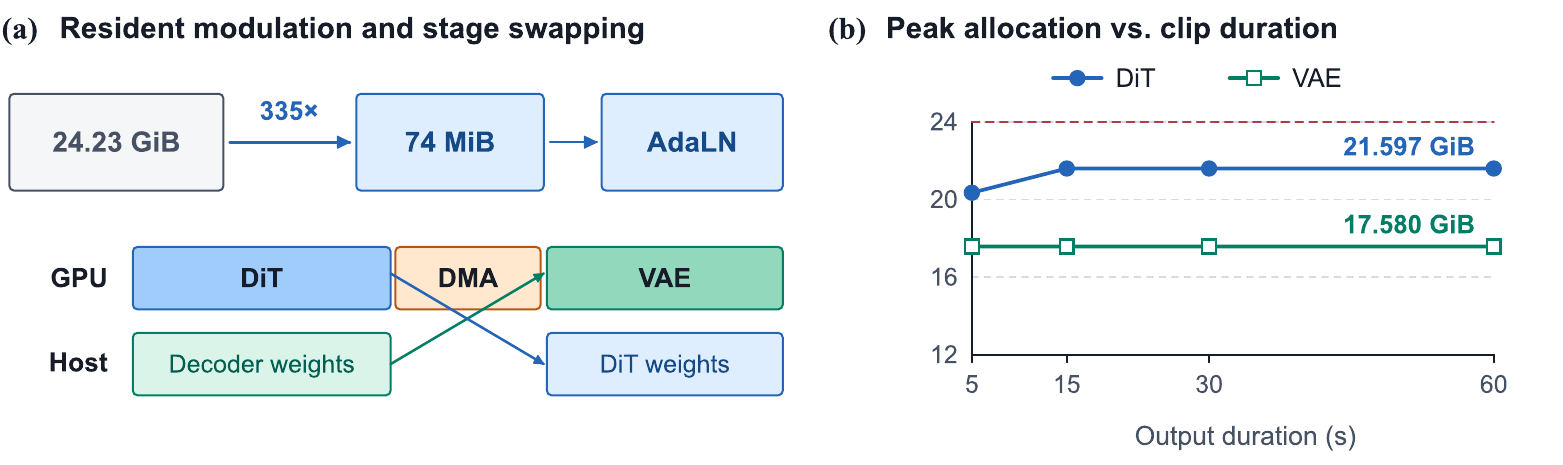}\fig{memory}{Peak allocation at a fixed resolution as duration grows.}{(a) Pinned host memory permits whole-stage transfers. The storage ratio applies only to modulation. (b) Separate stage peaks along one $768\times1{,}344$ trajectory. The dashed line marks 24 GiB.}
\tabtitle{Single-reference projection workload on one RTX 5090.}{The sweep uses 37 latent frames and 384 text tokens. Times and peak allocations are for the DiT.}
\begin{matrixdata}{lrrrr}
\toprule
Output grid & Tokens & 4 evals (s) & 6 evals (s) & Peak (GiB)\\
\midrule
$640\times 1152$ & 28,478 & 18.55 & 28.27 & 18.28\\
$768\times 1024$ & 30,302 & 20.64 & 30.95 & 18.63\\
$768\times 1344$ & 39,422 & 30.72 & 46.18 & 20.55\\
$1344\times 768$ & 39,422 & 30.72 & 46.11 & 20.55\\
$1536\times 672$ & 39,422 & 30.87 & 46.40 & 20.55\\
$1056\times 1920$ & 76,358 & 90.92 & 136.11 & 28.21\\
\bottomrule
\end{matrixdata}

\tabtitle{Cumulative checkpoints along a single rollout.}{The last three checkpoints span 15, 30 and 60 s. Peak is the DiT allocation. Handles count retained host-side latent data.}
\begin{matrixdata}{rrrrrrr}
\toprule
Frames & Windows & DiT (s) & VAE (s) & Total (s) & Peak (GiB) & Handles (MB)\\
\midrule
119 & 1 & 30.62 & 6.06 & 36.94 & 20.348 & 6.8\\
360 & 3 & 108.19 & 18.53 & 126.98 & 21.597 & 22.4\\
720 & 6 & 226.24 & 37.19 & 263.69 & 21.597 & 45.8\\
1440 & 12 & 459.51 & 74.40 & 534.17 & 21.597 & 92.4\\
\bottomrule
\end{matrixdata}

We retain latent handles on the host, move the trunk out once and decode the accumulated windows. Offloading took 0.256 s on this trajectory. From 15 to 60 s the DiT peak remains 21.597 GiB while host storage grows to 92.4 MB. A 24 GiB device is thus a plausible target for the measured 768p workloads. We measured these allocations on a 32 GiB RTX 5090. The larger grid requires a different memory budget.
\pagesection{twopass}
\tightdata
\subsection{Allocating denoising steps across two resolutions}
The first $k_1$ evaluations establish motion on a coarse grid. We enlarge the video latents by $1.5\times$ and use $k_2$ evaluations to refine that trajectory at the target resolution.
\par\vspace{8pt}\noindent\includegraphics[width=\linewidth]{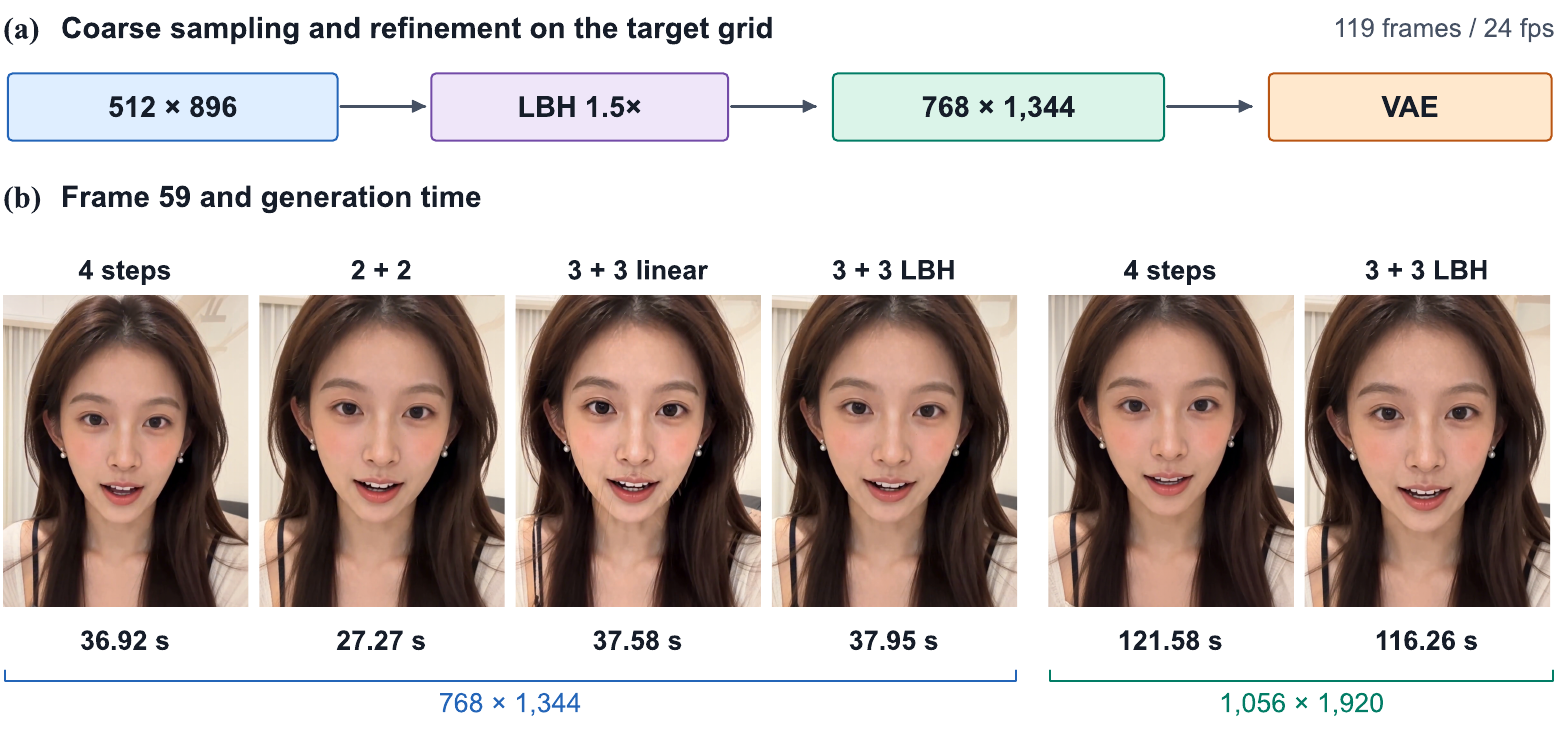}\fig{twopass}{Two-pass rendering on one GPU.}{(a) The 768p path. (b) Center crops from the archived 119-frame runs. The right pair renders directly on a $1{,}056\times1{,}920$ grid. Elapsed times include decoding.}

\bodyhead{Matching the upsampler's input distribution.}
The learned LBH two-dimensional convolution~\cite{lbh} $\mathcal U$ expects a second normalization with the video VAE channel statistics $(\mu,\sigma)$. For an already normalized latent,

\[
 z_{\rm high}=\sigma\odot\mathcal U\big((z_{\rm norm}-\mu)/\sigma\big)+\mu .
\]

In a paired reconstruction check, omitting this transform gives mean squared error 68.25. Applying it gives 0.0748 versus 0.1258 for trilinear interpolation, a 40.5\% reduction.
\tabtitle{All twelve single-seed rendering paths.}{Widths 768, 960 and 1,056 correspond to heights 1,344, 1,728 and 1,920. Times are in seconds. GiB is peak DiT allocation. SFace uses the common 768p evaluation grid. Stereo is the archived channel correlation.}
\begin{matrixdata}{rllrrrrr}
\toprule
Width & Steps & Lift & DiT + lift & Total & GiB & SFace & Stereo\\
\midrule
768 & 4 & -- & 30.86 & 36.92 & 20.76 & 0.8468 & 0.970\\
768 & 6 & -- & 47.03 & 53.10 & 20.76 & 0.8652 & 0.982\\
768 & 2+2 & 2D t1 & 21.20 & 27.27 & 20.76 & 0.8762 & 0.983\\
768 & 3+3 & Linear & 31.49 & 37.58 & 20.76 & 0.8669 & 0.986\\
768 & 3+3 & 3D & 32.05 & 38.13 & 20.76 & 0.8661 & 0.987\\
768 & 3+3 & 2D t1 & 31.87 & 37.95 & 20.76 & 0.8668 & 0.986\\
768 & 3+3 & 2D t2 & 31.92 & 38.00 & 20.76 & 0.8507 & 0.980\\
768 & 3+3 & 2D t4 & 31.92 & 38.00 & 20.76 & 0.8174 & 0.987\\
768 & 4+4 & 2D t1 & 42.38 & 48.46 & 20.76 & 0.8731 & 0.990\\
\midrule
960 & 3+3 & 2D t1 & 64.19 & 85.62 & 25.58 & 0.8936 & 0.983\\
1056 & 3+3 & 2D t1 & 88.06 & 116.26 & 28.44 & 0.8788 & 0.988\\
1056 & 4 & -- & 93.30 & 121.58 & 28.44 & 0.9040 & 0.985\\
\bottomrule
\end{matrixdata}

At 768p, $2{+}2$ reduces total time from 36.92 to \textbf{27.27 s} at equal evaluation count. The $3{+}3$ path takes 37.95 s versus 53.10 s for six full-resolution evaluations. For direct 1080p-class output, we refine latents from the $704\times1{,}280$ pass at $1{,}056\times1{,}920$. The latter path uses 28.44 GiB.
\pagesection{realita}
\section{Scaling SenseNova-Realita from four to eight GPUs}\label{sec:realita}
H3 carries history in the latent input. A causal generator can retain keys and values between chunks. We adapt our low-precision projections, two-group communication and parallel decoder to SenseNova-Realita~\cite{realita}. Each chunk adds 17 frames. We preserve dense context in the first layer, shorten the history in selected layers from 12,276 to 5,220 tokens in the 500 W RefA2VA run and update the cache on the fourth evaluation, saving a separate clean forward pass.
\par\vspace{8pt}\noindent\includegraphics[width=\linewidth]{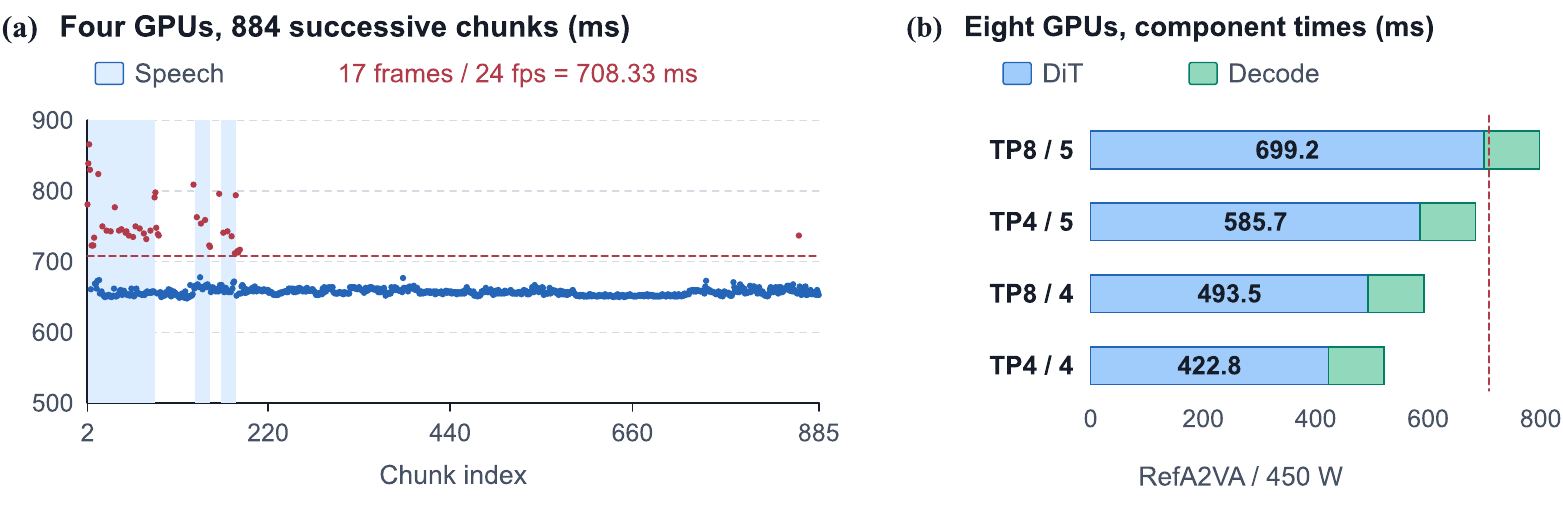}\fig{realita}{A four-GPU stream and an eight-GPU topology comparison.}{(a) Measurements start after two initial chunks. Shading indicates speech. (b) TP8 spans both switches. TP4 uses two context groups. Five passes use dense history and four use the compact cache. The dashed line represents the 24 fps budget.}

\bodyhead{Observed four-GPU throughput.}
The portrait stream produced 15,028 frames in 585.261 s of accumulated generation time, or \textbf{25.68 fps} for 626.167 s of media. Speech accounts for 35 of the 45 chunks over 708.33 ms. The 120 speech chunks average 24.74 fps and the remaining 764 average 25.83 fps. A separate short run of 22 chunks averages 23.12 fps. These clocks include conditioning charged to the chunk, denoising and decoding. They exclude publication and playback pacing.
\tabtitle{768p throughput by task at 500 W per GPU.}{For each orientation, we estimate fps as $17{,}000/(t_{\rm DiT}+t_{\rm dec})$ from component timings in ms. Ref2VA generates audio and video from visual references and text. RefA2V takes supplied audio and renders video. RefA2VA also synthesizes speech from a voice reference.}
\begin{matrixdata}{llrrrrr}
\toprule
Layout & Task & \multicolumn{3}{c}{$768\times1{,}344$} & \multicolumn{2}{c}{$1{,}344\times768$}\\
\cmidrule(lr){3-5}\cmidrule(l){6-7}
 & & DiT & Decode & fps & Total & fps\\
\midrule
TP4 & Ref2VA & 523.84 & 153.77 & 25.09 & 674.62 & 25.20\\
 & RefA2V & 517.13 & 130.48 & 26.25 & 652.06 & 26.07\\
 & RefA2VA & 524.32 & 153.77 & 25.07 & 682.77 & 24.90\\
\midrule
TP4$\times$CP2 & Ref2VA & 419.75 & 97.52 & 32.86 & 517.65 & 32.84\\
 & RefA2V & 419.89 & 66.49 & \textbf{34.95} & 487.40 & 34.88\\
 & RefA2VA & 420.31 & 97.52 & \textbf{32.83} & 518.49 & 32.79\\
\bottomrule
\end{matrixdata}
The four-GPU estimates span \textbf{24.9--26.3 fps}. At 450 W on eight GPUs, holding the compact cache and RefA2VA task fixed, moving from TP8 to TP4$\times$CP2 cuts DiT time from 493.51 to 422.80 ms ($-14.3\%$). With 98.71 ms of decoding, the estimate rises from 28.71 to 32.60 fps.

\bodyhead{Where the time goes in a speech turn.}
The longest continuous speech region spans 82 chunks. Its 1,394 frames take 56.424 s to generate, or 24.71 fps. All 31 chunks charged for condition encoding in the full run exceed the per-chunk budget. A live system must schedule this work against its buffered output. The H3 publication test measures this margin with fragment timestamps.
\pagesection{duration}
\tightdata
\subsection{Where the four-GPU path crosses 24 fps}
The decoder and the denoiser must jointly fit within 708.33 ms. At 450 W, a faster decoder alone leaves the four-GPU portrait RefA2VA path at 16.12 fps. Five passes with four dense layers and a compact cache give 18.95 fps. Reusing the last pass and keeping one layer dense gives 23.22 fps. The 500 W run reaches 25.07 fps with a shorter full sequence (12,276 vs. 12,747 tokens). Both power and workload change.
\tabtitle{Four-GPU RefA2VA component ablation.}{The NVFP4 decoder uses overlapping tiles. The compact runs keep four dense layers at five passes and one at four. Rows give steady-state component times in ms for 17 new frames. Power denotes the per-device limit.}
\begin{matrixdata}{llrrrr}
\toprule
History & Passes & Power (W) & DiT & Decode & fps\\
\midrule
Dense & 5 & 450 & 891.48 & 163.08 & 16.12\\
Compact & 5 & 450 & 734.14 & 163.08 & 18.95\\
Compact & 4 & 450 & 568.94 & 163.08 & 23.22\\
Compact & 5 & 500 & 678.27 & 153.77 & 20.43\\
Compact & 4 & 500 & 524.32 & 153.77 & 25.07\\
\bottomrule
\end{matrixdata}

\subsection{Does the PCIe grouping still matter with a causal cache?}
With the power limit held at 450 W, we change only the parallel layout within each row. With two groups of four GPUs, five dense passes and decoding together fit within 708.33 ms. A single eight-GPU group misses that target for both five-pass settings.
\tabtitle{Matched eight-GPU layouts for portrait RefA2VA.}{DiT times are in ms. The fps estimates add 98.71 ms for decoding in both layouts. Savings refer to DiT time relative to TP8.}
\begin{matrixdata}{lrrrrrr}
\toprule
 & & \multicolumn{2}{c}{TP8} & \multicolumn{2}{c}{TP4$\times$CP2} & \\
\cmidrule(lr){3-4}\cmidrule(lr){5-6}
History & Passes & DiT & fps & DiT & fps & Saving\\
\midrule
Dense & 5 & 699.19 & 21.31 & 585.73 & 24.84 & 16.2\%\\
Compact & 5 & 636.91 & 23.11 & 541.48 & 26.55 & 15.0\%\\
Compact & 4 & 493.51 & 28.71 & 422.80 & 32.60 & 14.3\%\\
\bottomrule
\end{matrixdata}
\subsection{One GPU at short and long durations}
H3 starts faster at 119 frames. Realita pays an initial cache cost, then reuses the cache over successive chunks. It overtakes H3 by the 15-second checkpoint. At one minute it generates 2.05 times as many frames per second, with a higher peak allocation of 28.96 GiB versus 21.60 GiB. This trade-off matters on machines with less memory.
\tabtitle{Cumulative single-GPU cost at $768\times1{,}344$, 450 W.}{The two engines emit different numbers of frames. We divide each frame count by its own elapsed time, including stage transfers and decoding.}
\begin{matrixdata}{lrrrrrr}
\toprule
 & \multicolumn{3}{c}{RH-H3 Infinite} & \multicolumn{3}{c}{SenseNova-Realita}\\
\cmidrule(lr){2-4}\cmidrule(l){5-7}
Target (s) & Frames & Time (s) & fps & Frames & Time (s) & fps\\
\midrule
5 &119&36.94&3.22&119&43.78&2.72\\
15 &360&126.98&2.84&357&82.64&4.32\\
30 &720&263.69&2.73&714&141.31&5.05\\
60 &1440&534.17&2.70&1428&258.79&5.52\\
\bottomrule
\end{matrixdata}

Thus the choice of backend depends on both shot duration and available memory. The next experiment keeps each backend fixed and varies how a script is divided into shots.
\pagesection{agents}
\tightdata
\section{Shot planning, live interaction and reference budgets}\label{sec:agents}
\subsection{One inference interface, two planning policies}
The worker accepts a prompt, references, a window length and an optional history handle. CinemaDirector can drop history at a cut. The live agent can shorten a window to respond sooner.
\par\vspace{8pt}\noindent\includegraphics[width=\linewidth]{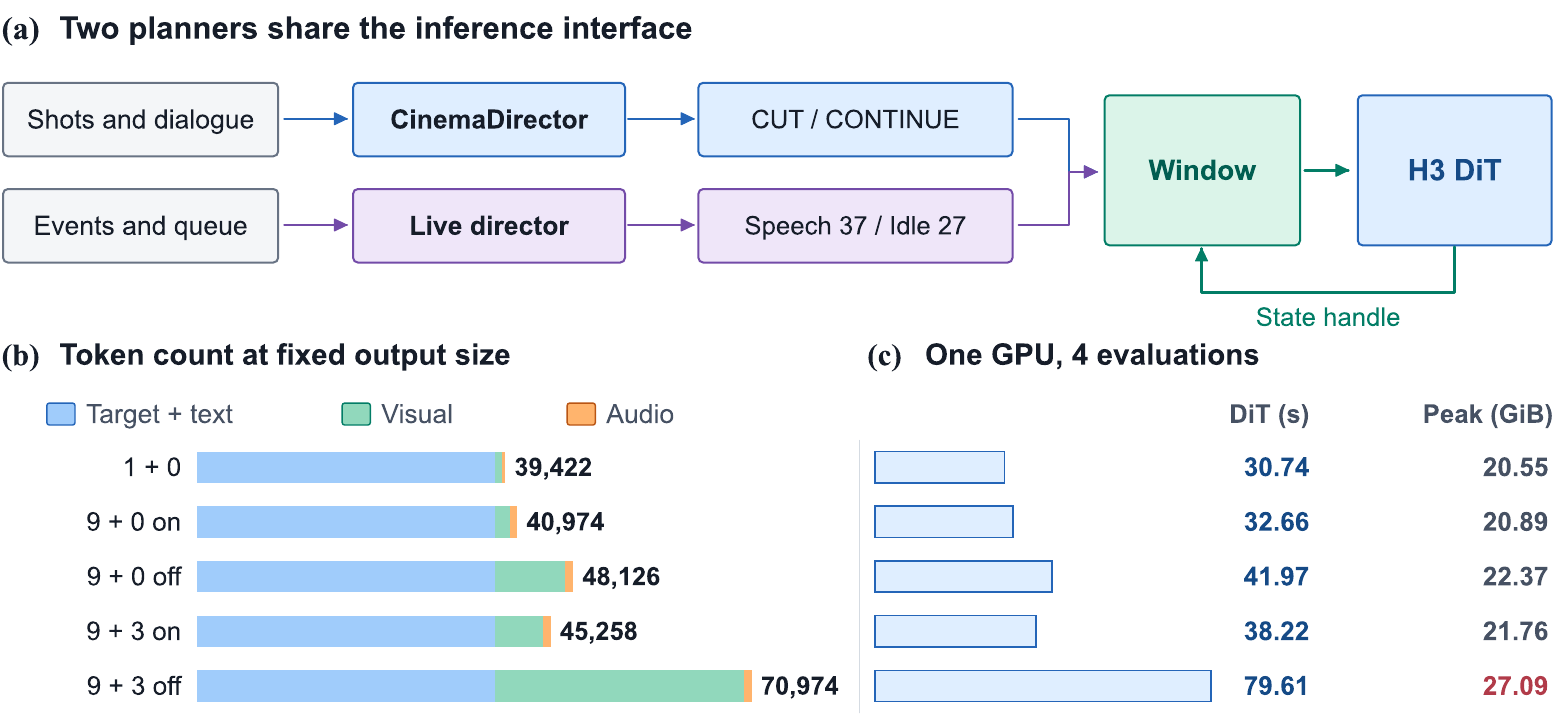}\fig{agents}{The planner controls both state and sequence length.}{(a) CinemaDirector chooses shot boundaries. The live agent can shorten idle windows. (b) Image and video counts precede the budget switch. (c) Measured four-step DiT time and peak allocation on one RTX 5090.}

\bodyhead{CinemaDirector.}
An asset registry maps characters to images and voice samples. A shot plan assigns dialogue and camera motion to individual windows. A continuation reuses the preceding latent handle. A cut starts a new shot while retaining selected assets. When no reference is supplied, the system can register a sharp, well-exposed frame and an active speech segment from a previous appearance.

\bodyhead{The $9{+}3$ budget.}
Nine still images and three video references occupy twelve visual slots. Up to three audio references are tracked separately. The allocator reduces the spatial token count per reference as the number of references grows. At $768\times1{,}344$ the offline target and text occupy $37{,}296+414+384=38{,}094$ tokens before adding any references.
\tabtitle{Reference allocation at fixed output resolution.}{I, V and A count images, 17-frame videos and audio clips. Each time averages two evaluations of the complete four-step path with the same reference layout.}
\begin{matrixdata}{llrrrr}
\toprule
I / V / A & Allocation & Ref. tokens & Total tokens & DiT (s) & Peak (GiB)\\
\midrule
0/0/0 & N/A & 0 & 38,094 & 29.366 & 20.254\\
1/0/0 & Exact & 1,008 & 39,102 & 30.427 & 20.504\\
1/0/1 & Exact & 1,328 & 39,422 & 30.741 & 20.548\\
2/0/1 & Budget ON & 1,776 & 39,870 & 31.312 & 20.661\\
3/0/1 & Budget ON & 1,088 & 39,182 & 30.588 & 20.477\\
6/1/2 & Budget ON & 3,412 & 41,506 & 33.400 & 20.952\\
9/0/3 & Budget ON & 2,880 & 40,974 & 32.664 & 20.887\\
9/3/3 & Budget ON & 7,164 & 45,258 & 38.220 & 21.763\\
9/0/3 & Budget OFF & 10,032 & 48,126 & 41.972 & 22.371\\
9/3/3 & Budget OFF & 32,880 & 70,974 & 79.614 & 27.088\\
\bottomrule
\end{matrixdata}
At full load, allocation cuts the reference count from 32,880 to 7,164 tokens, saving \textbf{52.0\%} in DiT time and \textbf{5.33 GiB}. Landscape rendering takes 38.237 s with the same budget. Smaller references may lose fine detail.
\pagesection{cinema}
\tightdata
\subsection{What changes when a planner splits the script?}
Eight 15-second cases (six landscape, two portrait) compare a repeated enhanced prompt with a three-window plan. H3 uses $2{+}2$ and Realita uses one pass. The plan assigns dialogue to individual windows and decides whether to cut or continue.
\par\vspace{8pt}\noindent\includegraphics[width=\linewidth]{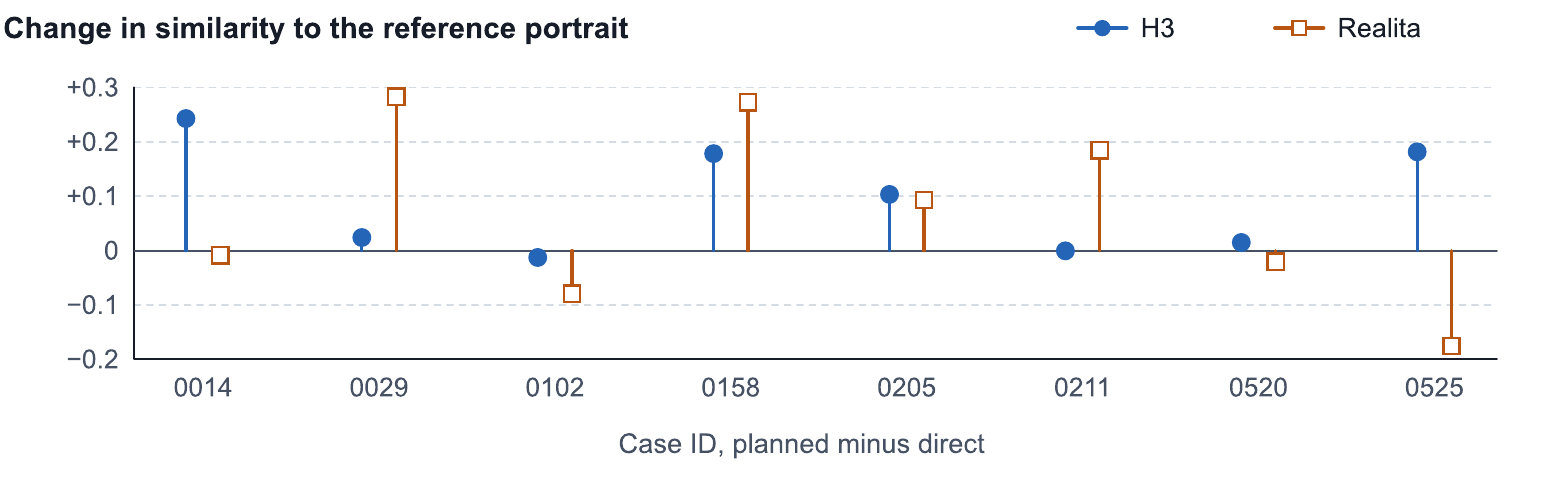}\fig{cinema}{Change in SFace after planning.}{Cases 0014, 0029, 0102, 0158, 0205, 0211, 0520 and 0525, in order.}
\tabtitle{All 56 outputs, averaged by case.}{Local times and peak DiT memory are for one GPU. External H3 runs use enhanced (E) or original (O) prompts under separate service settings.}
\begin{matrixdata}{llrrrrr}
\toprule
Engine & Prompt & Time (s) & GiB & SFace & Detection & Temporal $L_1$\\
\midrule
H3 & Direct & 89.46 & 21.62 & 0.2900 & 0.922 & 5.11\\
H3 & Planned & 87.00 & 21.38 & 0.3816 & 0.974 & 3.41\\
Realita & Direct & 94.18 & 28.98 & 0.3492 & 0.916 & 6.71\\
Realita & Planned & 100.42 & 28.94 & 0.4179 & 0.979 & 7.39\\
\midrule
H3-E & Site & -- & -- & 0.2485 & 0.843 & 9.09\\
H3-O & Site & -- & -- & 0.1595 & 0.771 & 7.16\\
SD2.5 & Site & -- & -- & 0.2852 & 0.801 & 5.03\\
\bottomrule
\end{matrixdata}

Mean H3 similarity rises from 0.2900 to 0.3816, improving in six pairs. Realita improves in four. Detection rates affect which frames enter the score.

\bodyhead{Does higher similarity come with less motion?}
We pair the portrait score with the mean absolute change in luminance between consecutive frames, $\Delta Y$. We use the first 357 frames to give every output the same span. This measure responds to motion, lighting and edits.
\tabtitle{Eight matched H3 scripts.}{D repeats the direct prompt and P uses the plan. The last two columns count transitions with $\Delta Y<1$ among 356 adjacent pairs per clip. SFace is measured on detected faces.}
\begin{matrixdata}{lrrrrrr}
\toprule
 & \multicolumn{2}{c}{SFace} & \multicolumn{2}{c}{Mean $\Delta Y$} & \multicolumn{2}{c}{$\Delta Y<1$}\\
\cmidrule(lr){2-3}\cmidrule(lr){4-5}\cmidrule(lr){6-7}
Case & D & P & D & P & D & P\\
\midrule
0014 & 0.4119 & 0.6548 & 4.005 & 3.947 & 0 & 6\\
0029 & 0.1731 & 0.1972 & 4.196 & 2.092 & 0 & 112\\
0102 & 0.7624 & 0.7498 & 2.185 & 2.464 & 6 & 40\\
0158 & 0.1009 & 0.2793 & 4.974 & 3.483 & 3 & 28\\
0205 & 0.4331 & 0.5365 & 4.994 & 2.638 & 0 & 54\\
0211 & 0.0149 & 0.0145 & 3.007 & 1.137 & 49 & 201\\
0520 & 0.3047 & 0.3197 & 6.855 & 3.898 & 0 & 9\\
0525 & 0.1192 & 0.3009 & 3.061 & 2.157 & 1 & 42\\
\bottomrule
\end{matrixdata}
\pagesection{motion}
\subsection{Separating identity retention from shot dynamics}
Planning reduces mean frame-to-frame luminance change in seven of eight H3 pairs. Across cases the mean falls from 4.160 to 2.727, and transitions below one luminance level rise from 59 to 492 out of 2,848 per group. A quieter shot can make a portrait easier to match. Individual cases help distinguish these two effects.
\par\vspace{8pt}\noindent\includegraphics[width=\linewidth]{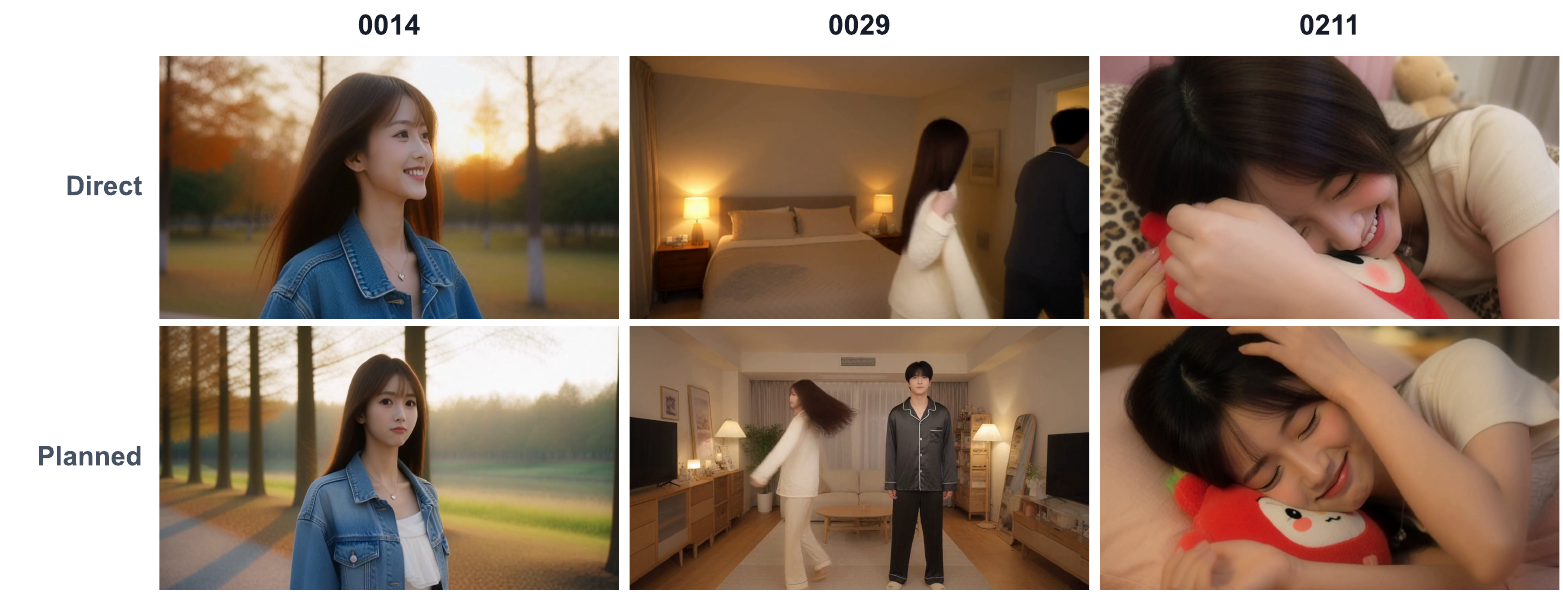}\fig{shots}{Matched H3 renders at 7.5 s.}{The upper row repeats the prompt and the lower row follows the plan. At frame 180 the action can be at different stages.}

\bodyhead{Two contrasting cases.}
In 0014, face detection is complete with either prompt. SFace rises by 0.2429, while the mean luminance change differs by only 0.058. In 0211, the planned clip has 201 low-change transitions, up from 49, yet SFace changes by just $-0.0004$. The largest increase in portrait similarity and the largest increase in near-static transitions occur in different cases. The means alone cannot tell us whether a plan preserves a character during rapid motion.

For Realita the average temporal $L_1$ rises from 6.71 to 7.39. Planners can change the timing of actions differently across generators. Comparing frames at a common timestamp is useful for pacing, but an action can begin earlier under one plan.
\subsection{How much refinement should a planner request?}
We now hold the script and shot boundaries fixed and vary the number of denoising evaluations at each resolution. A separate run of case 0014 starts a shot and continues it twice. The first pass sets the trajectory, so changing both counts can change motion as well as spatial detail.
\tabtitle{Rendering a fixed plan for case 0014 on one GPU.}{Time includes decoding. Laplacian variance measures spatial variation. The last two columns give the largest luminance change near each of two boundaries.}
\begin{matrixdata}{lrrrrr}
\toprule
Steps & Time (s) & Peak (GiB) & Laplacian var. & Seam 1 & Seam 2\\
\midrule
2+2 & 87.36 & 21.622 & 47.0 & 3.93 & 3.09\\
3+3 & 124.94 & 21.622 & 69.6 & 1.61 & 3.37\\
4+4 & 161.41 & 21.623 & 66.0 & 1.5 & 1.6\\
\bottomrule
\end{matrixdata}
Moving from $2{+}2$ to $3{+}3$ increases spatial variation from 47.0 to 69.6. Spending a further 36.47 s on $4{+}4$ leaves it at 66.0. This example illustrates why a fixed step count alone gives little information about fine detail or continuity.

In a fixed film plan extra evaluations extend rendering time. In live generation they also extend the wait before an incoming event can change the next window.
\pagesection{live}
\tightdata
\subsection{Live interaction and the cost of waiting}\label{sec:live}
The live planner groups dialogue at phrase boundaries and budgets speaking time before choosing a window. Shortening idle windows limits how long an arriving event waits for the next decision. One encoder feeds the local fragmented MP4 hub and downstream sinks.
\par\vspace{8pt}\noindent\includegraphics[width=\linewidth]{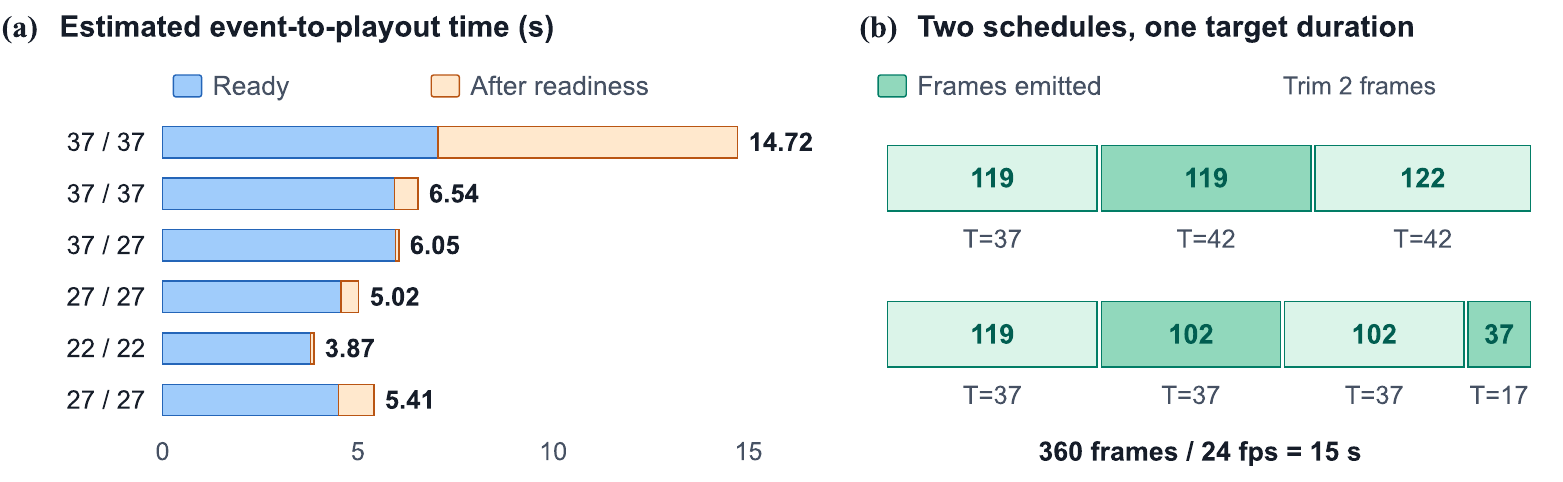}\fig{playout}{Trading lookahead for response time.}{(a) Rows follow the live settings below. Each bar ends at estimated playout. (b) Window lengths $T$ map to emitted frame counts after overlap handling.}
\tabtitle{Earlier live scheduling study at $640\times1{,}152$.}{Lengths count latent frames. Lead, event-to-ready and estimated event-to-playout times are in seconds. RTF here covers generation. No in-progress idle window was interrupted.}
\begin{matrixdata}{llrrrrr}
\toprule
Stream & Speech / idle & Lead & RTF & Events & Ready & Est. playout\\
\midrule
HLS & 37 / 37 & 4.25 & 0.8891 & 2 & 7.049 & 14.723\\
fMP4 & 37 / 37 & 0.65 & 0.8912 & 3 & 5.938 & 6.538\\
fMP4 & 37 / 27 & 0.65 & 0.9146 & 2 & 5.968 & 6.048\\
fMP4 & 27 / 27 & 0.55 & 0.9438 & 3 & 4.567 & 5.021\\
fMP4 & 22 / 22 & 0.45 & 1.0307 & 2 & 3.793 & 3.873\\
fMP4 & 27 / 27 & 1.05 & 0.9427 & 3 & 4.503 & 5.410\\
\bottomrule
\end{matrixdata}

With 37-frame speech windows, reducing idle length from 37 to 27 cuts the estimated response from 6.54 to 6.05 s. At 22 frames the response falls to 3.87 s but generation falls behind playback. This estimate uses server timestamps and buffering offsets. The ten-minute benchmark instead fixes all windows at 37 and measures actual local fragment publication.

\subsection{Fitting an exact duration in H3}
With continuous history, $T_w=7+5q_w$ gives $F=22+17\sum_w q_w$ frames. Both schedules yield 362 frames. Trimming two gives 15 s. The three-window schedule emits 119, 119 and 122 frames. It is faster and has a lower neighborhood peak on both device counts.
\tabtitle{Two 360-frame schedules at $768\times1{,}024$.}{In this single-reference test, timing excludes publication and includes single-GPU offloading. Exact and Scan report peak frame differences at and around boundaries. SFace compares the final segment with the portrait.}
\begin{matrixdata}{llrrrrr}
\toprule
GPUs & Latent lengths & Time (s) & Exact & Scan & CER & SFace\\
\midrule
8 & 37+42+42 &13.67&4.74&6.67&0&0.8623\\
8 & 37+37+37+17 &14.53&4.34&14.05&0&0.8011\\
1 & 37+42+42 &89.72&4.77&6.40&0&0.8627\\
1 & 37+37+37+17 &90.72&5.14&7.39&0.0167&0.7907\\
\bottomrule
\end{matrixdata}
On eight GPUs, the ranking reverses at the exact boundaries. The four-window peak there is 4.34. The scan reaches 14.05 at frame 328, five frames after the last boundary at 323.
\pagesection{discussion}
\section{Discussion and related work}
\bodyhead{Attention and parallelism.}
FlashAttention reduces off-chip memory traffic through tiling. Later versions use asynchronous execution and pipelining to hide latency~\cite{fa,fa3,fa4}. Sliding Tile Attention represents video locality with regular tiles~\cite{sta}. We build on the low-precision compensation and kernel pipeline of DeCo-Attention~\cite{deco}. Ring Attention overlaps computation and transfers, SparSP exploits sparse routing, and DexAttention plans work online~\cite{ring,spar,dex}. In H3, two input layouts recur. We exploit this structure to prepare transfer spans, branch indices, and CUDA graphs ahead of time.

\bodyhead{Long-form generation.}
StreamingT2V derives conditioning from prior clips. Self Forcing introduces generated history during training, and FreqForcing studies spectral drift~\cite{stream,self,freq}. With fixed model weights, we intervene separately on historical inputs and newly generated video latents during joint audiovisual inference, tracing what passes to the next window.

\subsection{What carries over across architectures?}
Bounded attention caches can preserve selected context as a causal stream grows~\cite{sink}. Realita can reuse that state because it generates successive chunks causally. The bidirectional H3 transformer revisits the entire current window at each noise level. We therefore keep the seven video latent frames needed to reconstruct the next input and reuse the spatial layout of the attention mask. The keys, values and attention scores are recomputed. The reusable part of the implementation is the mapping between sequence layout, communication groups and work on each GPU.

\bodyhead{The cost of a complete second of media.}
In S1 and S2, the denoiser occupies 438.62 and 438.77 s. Decoding occupies another 143.23 and 143.32 s. A shorter denoising path makes the decoder a larger part of the remaining cost. At 24 fps, the useful unit of work is a complete interval of synchronized audio and video. In particular, the 34.95 fps Realita mode can use supplied audio, whereas H3 must also generate and publish a stereo track.

\subsection{What does a smaller latent distance look like?}
The same feedback rule that limits the cost of a long shot also narrows the path through which errors propagate. In the two scenes below, the first window and noise sequence are held fixed within each row. Each setting runs freely after the first window, so the images include the effects of earlier decisions.
\par\vspace{8pt}\noindent\includegraphics[width=\linewidth]{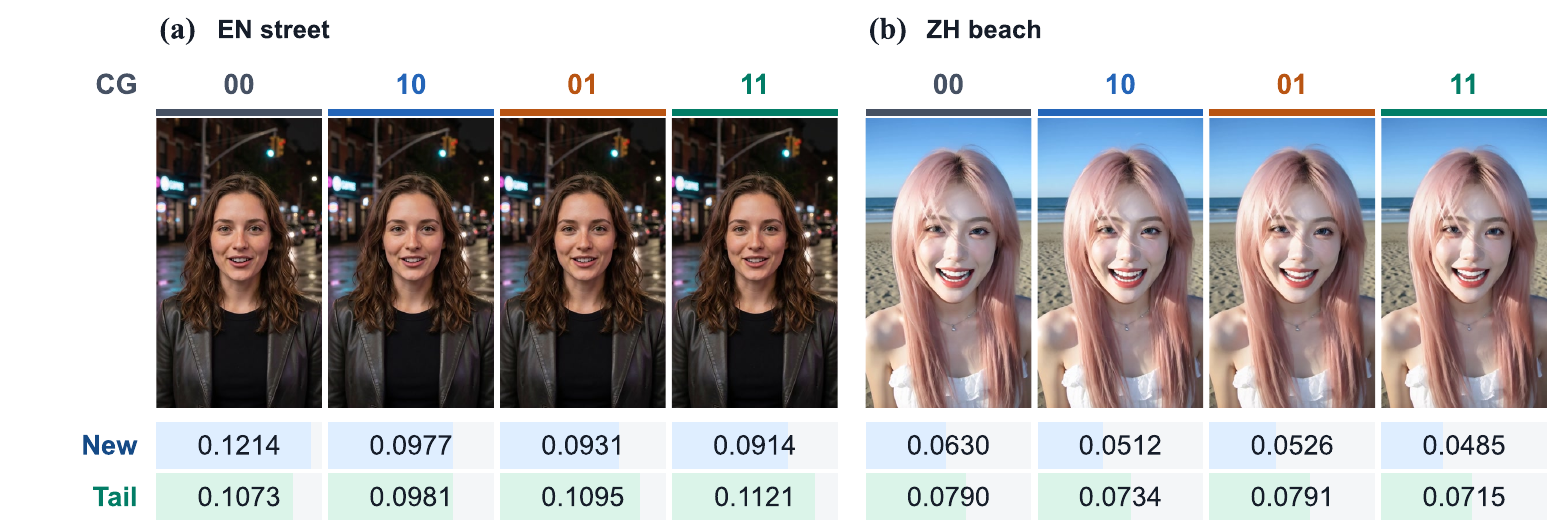}\fig{scenes}{Correction ablations at the same instant.}{Frame 583, indexed from zero, is offset 56 in the sixth window. Columns toggle history correction $C$ and output correction $G$. Values are mean latent covariance distances over five continuations.}

In both scenes $C$ and $G$ together bring the new region closer to the reference. For the seven-frame tail the same intervention moves the street and beach scenes in opposite directions. A still image shows the composition at one instant. To test the mechanism we need the tail statistic, the transition into the next window and the resulting motion. This distinction also matters when CinemaDirector deliberately changes the scene.
\pagesection{conclusion}
\subsection{What the comparisons establish}
\bodyhead{From operators to publication.}
We keep the released checkpoint fixed across 42 runs of the H3 timing and feedback experiments. B and C change how the same keys and values cross the link and produce identical media. A and D change the numerical and attention paths together. Only D has ten-minute publication traces. The training, precision, anchoring and deployment studies vary checkpoints, decoders or resolutions, so their speedups cannot be multiplied.

\bodyhead{Hardware and workload.}
Our results cover one dual-socket host with eight consumer GPUs and a fixed two-partition PCIe topology. GPU-seconds assume exclusive use of the machine. They do not determine energy cost or multi-node economics. Both long runs use the same subject and a repeating script alternating speech and silence. The first fragment takes over six seconds. Cold starts, network jitter, and concurrent requests require separate tests.

\bodyhead{Quality and duration.}
One ten-minute trajectory per ablation setting cannot separate population effects of subject, script, and seed. Anchoring to the first window may suppress genuine motion or scene changes. Switching the reference improves short-run tail statistics. Longer evaluations across subjects, sustained speech, and cuts should include audiovisual synchrony, speech intelligibility, and blinded ratings. We treat windows, fragments, and sampled frames as dependent observations and report descriptive comparisons.

\bodyhead{When a longer shot helps.}
A long shot spreads the cost of initialization over more frames. A cut can reset drift but also discards history that would have supported the next action. An interactive system faces a third constraint, since it must leave time for unanticipated input. These trade-offs explain why we evaluate throughput, continuation and response latency separately.

\section{Conclusion}
RH-H3 Infinite sustains \textbf{end-to-end $1{:}1$ generation for ten minutes} with a 33B audiovisual diffusion transformer on eight RTX 5090 GPUs connected by two PCIe switches without NVLink. Two independent launches each produced 600.167~s of video and stereo audio in 596.061 and 596.697~s from the first request after warm-up through local publication. Each second of finished media cost about 7.95 GPU-seconds. With 650 ms of buffering after the first fragment, all 602 fragments met their simulated playback deadlines.

The central design choice is to keep the window fixed and exploit what repeats. The four-step student learns from its own history. NVFP4-RHT16 fuses activation rotation and packing. One sparse mask determines which key and value tiles cross the switches and how each CUDA kernel prefetches and refills them. In speech windows this cuts requested bytes per GPU pair and sparse layer by 66.81\%. With the mask held fixed, compaction moves all four paired mean intervals below the 4.25~s playback budget. Repeated across 140 continuations, the small margin per window covers startup and finalization.

Repetition also exposes the model to its own errors. Joint correction of history and output reduces covariance distance by 16.7\% across the 30 new video latents over ten minutes. For the last seven, that distance barely changes. Matching the reference to these seven frames improves tail distance in all four short-run pairs. Long-form evaluation should therefore inspect the state that the next window will actually consume. For fixed cameras, Y3 delays the scene anchor by one evaluation and eliminates large jumps across 11 seams.

Deployment changes which state is worth keeping. On one GPU, Curve-AdaLN reduces modulation storage by a factor of 335 and two-pass sampling reserves high-resolution work for refinement. On four GPUs the causal Realita backend delivers 25.68 fps through decoding. CinemaDirector and the live agent decide when to retain history, when to cut and when to respond. Their adaptive reference budget cuts denoising time by 52.0\% at full load. The next step is to shorten the wait for the first fragment while preserving identity and speech synchronization through longer conversations and deliberate camera changes.
\pagesection{references}
\section*{Reproducibility}
\pdfbookmark[1]{Reproducibility}{repro}\phantomsection\label{sec:repro}
\bodyhead{Environment.}
For the H3 timing runs we set a 450\,W power limit on each of eight RTX 5090 GPUs. We used driver 580.95.05, PyTorch 2.14.1+cu130, CUDA 13.0, Triton 3.8.0, and 64 OpenMP threads. We used revision \texttt{eac79c5} with H.264 NVENC preset P4, CQ 13, a 48-frame keyframe interval and 192\,kb/s AAC.
\bodyhead{Prequantized weights.}
We load the single file \texttt{rh\_h3\_infinite\_exp4c\_g080\_nvfp4.safetensors} with SHA-256 prefix \texttt{26f50280d133f033}.

\bodyhead{Protocol.}
We warm up five windows. The two long timing runs start at seeds 88000 and 89000 and increment the seed each window. With zero-based indexing, windows 3, 4, 5, 8, 9, and 10 contain speech in each 13-window cycle. The speed ablation runs in order D, C, B, A, E and then in reverse. Each launch uses both seeds in sequence. The four continuation settings run separately from seed 88000. The six-window script uses speech in windows 1, 2, 4, and 5. The 42 runs span 1,202 windows and 123,528 frames, comprising 22 timing runs, 12 continuation ablations, and 8 reference-validation runs (4 pairs). There are 27 distinct file hashes. S1 and setting 11 of the long ablation were collected separately and yielded identical files.

\bodyhead{Noise schedule.}
Our nonuniform grid draws on the six-evaluation Pika H3 Flex schedule~\cite{pika}. For $u=(1,0.50,0.15,0.05,0)$, use $\sigma=su/[1+(s-1)u]$ with $s=12$ for video and $s=3$ for audio. The video history coefficients in Eq.~\eqref{eq:noise}, ordered from oldest to newest, are
\[
\begin{aligned}
 \alpha_1=\alpha_4=\beta_1=\beta_4&=(0.50,0.45,0.38,0.30,0.24,0.14,0.06),\\
 \alpha_2=\alpha_3&=(0.50,0.45,0.38,0.30,0.26,0.16,0.09),\\
 \beta_2=\beta_3&=(0.50,0.45,0.38,0.34,0.32,0.20,0.11).
\end{aligned}
\]

\bodyhead{Training data and objectives.}
Exp4c draws from 280 teacher-generated cases (256 training, 24 validation) and 720 live-action takes cut into 3,008 windows with 6,016 paired English and Chinese annotations. Each window has two descriptions. The default probability of live action is 0.58, with a 0.35 conditional probability of Chinese. The free branch samples uniformly from all four exits. The anchored branch samples the third and fourth evaluations with probabilities 0.45 and 0.55, respectively. These are zero-based indices 2 and 3, corresponding to $u=0.15$ and $u=0.05$. Following the use of decoded crops in Vidu S3~\cite{vidu}, we evaluate LPIPS and DINOv2 features~\cite{lpips,dino} on $256\times256$ crops from the interior and tail in the free branch, and the tail alone in the anchored branch.
\tabtitle{Default loss weights.}{VSD denotes variational score distillation. IDM matches internal feature distributions. Paired entries are video / audio.}
\begin{matrixdata}{lrrrrrrr}
\toprule
Path & VSD & IDM & Regression & Phase & Spectral & Stereo & Perceptual\\
\midrule
Free & 0.35 / 0.35 & 0.85 & -- & 0.65 & 0.25 & $0.30b$ & 0.45\\
Anchored & -- & -- & $0.35$ / $0.15a$ & 0.50 & 0.125 & $0.15b$ & 0.225\\
\bottomrule
\end{matrixdata}
Set $a$ to 1 for teacher audio, 0.25 for clean real speech and 0 for noisy material. Set $b=1$ for $a>0$ and 0.15 otherwise. The first free exit disables perceptual loss and scales the spectral term by 0.15. The second halves perceptual loss. IDM weights audio by $0.35\max(a,0.25)$.

\bodyhead{Offline speech scoring.}
We align the 48 kHz AAC track by packet timestamps, pad each speech block by 250 ms per side, average channels and resample to 16 kHz. Whisper small runs in CPU INT8 with beam size five, temperature zero, a fixed language, no voice activity filter, no prompt and no prior text. We withhold both the reference lines and preceding transcripts so that each block is scored independently of text cues. We compare lowercased English words without diacritics or simplified Chinese alphanumeric characters using minimum edit distance. The archive includes raw and normalized transcripts for all 154 blocks.

\bodyhead{Use of generative AI.}
We used OpenAI Codex to help plan ablations, write analysis scripts, check implementation details, review related work, prepare figures, and draft, translate and revise the manuscript. We used scripts to recompute timings from archived logs and verify Tables 2 and 31 against the checkpoint and seam records.
\pagesection{bib}
\pdfbookmark[1]{References}{refs}
\renewcommand{\refname}{References}

\end{document}